\pdfoutput=1
\documentclass[journal]{IEEEtran}
\usepackage{glossaries}
\usepackage{amsmath,amssymb,amsfonts, mathtools}

\usepackage{graphicx}

\usepackage[linesnumbered,ruled,vlined]{algorithm2e}
\SetKw{At}{At}
\usepackage{textcomp}
\usepackage{etoolbox}
\usepackage{amsthm}

\usepackage{cite}
\usepackage{booktabs}
\usepackage[table]{xcolor}
\usepackage[bottom]{footmisc}
\usepackage[colorlinks=true, linkcolor=blue, citecolor=blue, urlcolor=blue]{hyperref}
\usepackage{textgreek}
\usepackage{listings}
\SetKwInput{KwInput}{Input}             
\SetKwInput{KwOutput}{Output}       
\SetKwInput{KwNoteA}{$\star$ \textbf{Training Stage}}   
\SetKwInput{KwNoteB}{$\star$ \textbf{Verification Stage}}    
\usepackage{subcaption}

\usepackage{balance}
\usepackage{soul}
\usepackage{multirow} 
\usepackage{acro}
\DeclareAcronym{6G}{
  short = 6G,
  long  = sixth-generation
}
\DeclareAcronym{RSS}{
  short = RSS,
  long  = received signal strength
}
\DeclareAcronym{ED}{
  short = ED,
  long  = enhanced distance
}
\DeclareAcronym{OFDM}{
  short = OFDM,
  long  = orthogonal frequency division multiplexing
}
\DeclareAcronym{TTD}{
  short = TTD,
  long  = true-time-delay
}
\DeclareAcronym{ULA}{
  short = ULA,
  long  = uniform linear array
}
\DeclareAcronym{UPA}{
  short = UPA,
  long  = uniform planar array
}
\DeclareAcronym{UCA}{
  short = UCA,
  long  = uniform circular array
}
\DeclareAcronym{LoS}{
  short = LoS,
  long  = line of sight
}
\DeclareAcronym{CFO}{
  short = CFO,
  long  = carrier frequency offset
}
\DeclareAcronym{TDD}{
  short = TDD,
  long  = time division duplexing
}
\DeclareAcronym{FDD}{
  short = FDD,
  long  = frequency division duplexing
}
\DeclareAcronym{EKF}{
  short = EKF,
  long  = extended Kalman filter
}
\DeclareAcronym{UWB}{
  short = UWB,
  long  = ultra wideband
}
\DeclareAcronym{AWGN}{
  short = AWGN,
  long  = additive white Gaussian noise
}
\DeclareAcronym{MIMO}{
  short = MIMO,
  long  = multiple-input multiple-output
}
\DeclareAcronym{AoA}{
  short = AoA ,
  long  = angle of arrival
}
\DeclareAcronym{AoD}{
  short = AoD,
  long  = angle of departure
}
\DeclareAcronym{SNR}{
  short = SNR,
  long  = signal-to-noise ratio
}
\DeclareAcronym{BER}{
  short = BER,
  long  = bit error rate
}
\DeclareAcronym{DFT}{
  short = DFT,
  long  = discrete Fourier transform
}
\DeclareAcronym{3GPP}{
  short = 3GPP,
  long  = third generation partnership project
}
\DeclareAcronym{BS}{
  short = BS,
  long  = base station
}
\DeclareAcronym{AP}{
  short = AP,
  long  = access point
}
\DeclareAcronym{PL}{
  short = PL,
  long  = physical layer
}
\DeclareAcronym{PLA}{
  short = PLA,
  long  = physical layer authentication
}
\DeclareAcronym{mmWave}{
  short = mmWave,
  long  = millimeter wave
}
\DeclareAcronym{CIR}{
  short = CIR,
  long  = channel impulse response
}
\DeclareAcronym{RF}{
  short = RF,
  long  = radio frequency 
}
\DeclareAcronym{ROC}{
  short = ROC,
  long  = receiver operating characteristics 
}
 \DeclareAcronym{RIS}{
  short = RIS,
  long  = reconfigurable intelligent surfaces 
}

\DeclareAcronym{PLS}{
  short = PLS,
  long  = physical layer security 
}

\DeclareAcronym{THz}{
  short =  THz,
  long  = terahertz
}

\DeclareAcronym{GAI}{
  short =  GAI,
  long  = generative artificial intelligence
}

\DeclareAcronym{GAN}{
  short =  GAN,
  long  = generative adversarial networks 
}
\DeclareAcronym{LSTM}{
  short =  LSTM,
  long  = long short-term memory
}
\DeclareAcronym{GRU}{
  short =  GRU,
  long  = gated recurrent unit
}

\DeclareAcronym{CSI}{
  short =  CSI,
  long  = channel state information
}

\DeclareAcronym{CNN}{
  short = CNN,
  long  = convolutional neural network
}

\DeclareAcronym{DNN}{
  short = DNN,
  long  = deep neural network
}

\DeclareAcronym{RNN}{
  short = RNN,
  long  = recurrent neural network
}

\DeclareAcronym{SVM}{
  short = SVM,
  long  = support vector machine
}

\usepackage{colortbl}
\usepackage{xcolor}
\definecolor{lightblue}{RGB}{220,235,255}
\usepackage{graphicx}
\usepackage[normalem]{ulem}

\usepackage{lscape}

 \usepackage[compact]{titlesec}
 \titlespacing{\section}{1.0pt}{*1.0}{*1}
\titlespacing{\subsection}{1.1pt}{*1.1}{*1}
 \titlespacing{\subsubsection}{1pt}{*1}{*1}
\SetAlCapNameFnt{\scriptsize}
 \SetAlCapFnt{\scriptsize}
 \SetAlFnt{\small}
\begin{document}
 \title{Conditional ACGAN for Physical Layer Authentication Against Malicious RIS Spoofing} 
\author{
    \IEEEauthorblockN{Amira Bendaimi,}
    \IEEEmembership{Graduate Student Member, IEEE,}
 	\IEEEauthorblockN{Asmaa Abdallah,}
    \IEEEmembership{Senior Member, IEEE,}\\
    \IEEEauthorblockN{Abdulkadir Celik,}
    \IEEEmembership{Senior Member, IEEE,}
     \IEEEauthorblockN{Ahmed Eltawil,}
     \IEEEmembership{Senior Member, IEEE,}\\
  	\IEEEauthorblockN{and}
	\IEEEauthorblockN{Hüseyin Arslan,}
	\IEEEmembership{Fellow, IEEE}
\thanks{Amira Bendaimi and Hüseyin Arslan are with the Department of Electrical and Electronics Engineering, Istanbul Medipol University, Istanbul, 34810, Turkey (email: amira.bendaimi@std.medipol.edu.tr, huseyinarslan@medipol.edu.tr).}
\thanks{Asmaa Abdallah, and Ahmed M. Eltawil are with the Computer, Electrical, and Mathematical Sciences and Engineering Division, King Abdullah University of Science and Technology, Thuwal 23955, Saudi Arabia (e-mail:  asmaa.abdallah@kaust.edu.sa; ahmed.eltawil@kaust.edu.sa)}
\thanks{Abdulkadir Celik is with the Department of Electronics and Computer Science, University of Southampton, Southampton, SO17 1BJ, U.K. (email: a.celik@soton.ac.uk)}
}
\maketitle
\begin{abstract}
Reconfigurable intelligent surfaces (RISs) have emerged as a promising technology to enhance wireless communication performance. However, their passive operation introduces critical security vulnerabilities that remain largely unexplored. In this work, we address an RIS-based spoofing attack in a distributed multi-RIS network, wherein a malicious M-RIS attempts to impersonate one of several legitimate L-RIS entities to deceive the base station (BS) and gain unauthorized network access. To counter this threat, we propose a lightweight, scalable physical layer authentication (PLA) framework built upon a conditional auxiliary classifier generative adversarial network (ACGAN), where pilot-based received signals serve as unique RF signatures. The proposed method effectively captures discriminative channel structure without requiring prior knowledge of the attacker’s behavior. Utilizing our proposed GAN-based dual-head identity authentication (GDIA) score, the discriminator simultaneously performs binary detection of the M-RIS and multi-class identification of L-RIS indices without incurring additional signaling overhead. To enable feature selection and  discriminator size reduction, DeepSHAP is further integrated into both discriminator heads to identify the most influential cascaded channel features driving authentication decisions and to guide reduction in input dimensionality and model size. Extensive simulations demonstrate that the proposed framework achieves an average of $97.0\%$ binary detection accuracy under a single active attacker, degrading to $88.0\%$ accuracy under multiple colluding attackers, alongside $99.74\%$ multi-class RIS identification accuracy, outperforming one-class baseline benchmarks. The DeepSHAP-guided methodology {reduces input features} by $93.9\%$, the trainable parameters by $90.2\%$ and CPU inference latency by $93.8\%$, at an average authentication performance drop of $12.6\%$ across the evaluated M-RIS attack sources.
\end{abstract}
\begin{IEEEkeywords}
Physical layer authentication, Malicious M-RIS, spoofing attack, generative AI, conditional ACGAN, DeepSHAP, feature attribution, and Shapley values.
\end{IEEEkeywords}
\IEEEpeerreviewmaketitle
\section{Introduction}
\IEEEPARstart{R}{econfigurable} intelligent surfaces (RISs) have emerged as a promising technology for next-generation wireless networks that offer the potential to enhance communication performance through improved signal coverage, increased system capacity, enhanced energy efficiency, and strengthened physical layer security against malicious adversaries \cite{illi2023physical}. For instance, an RIS can be utilized for secret key generation by constructing a time-varying channel environment and introducing artificial randomness to boost the secret key rate in static environments \cite{lu2021reconfigurable,lu2023joint,hu2021intelligent}. Additionally, an RIS can generate carefully controlled interference patterns to disrupt malicious jammers, thereby effectively neutralizing their impact \cite{sun2024multi}. Furthermore, RISs have the potential to enhance \ac{PLA} against spoofing and impersonation attacks by leveraging their inherent channel characteristics \cite{zhang2023tag,bendaimi2024leverage,bendaimi2024beam}. Despite the benefits offered by their reconfigurability, ease of deployment, and passive operation, RISs may introduce new security vulnerabilities when improperly deployed or maliciously controlled, which enable adversaries to compromise communication networks \cite{arslan2025reconfigurable}. For instance, adversaries can covertly deploy an RIS as a passive jammer that interferes with legitimate transmissions and degrades their communication quality by adjusting the amplitude and phase of the reflected signals \cite{11005403}. A malicious RIS can also spoof the sensing function of integrated sensing and communication (ISAC) systems by reflecting deceptive radar echoes~\cite{shui2025analysis}. Additionally, attackers can manipulate the RIS configuration to maximize intercepted information and eavesdropping capability. Hence, the confidentiality of the communication network is compromised, posing critical security risks \cite{11005403,wang2022wireless,alakoca2022metasurface}.
\begin{table}[t]
\caption{{Comparison with related work.}}
\centering
\scalebox{0.8}{
\begin{tabular}{c|ccccc}
\hline
\rowcolor{lightblue!40}
\textbf{Reference} &
\textbf{M-RIS Attack} &
\textbf{Detection} &
\textbf{Classification} &
\textbf{Scalability} &
\textbf{Explainability} \\
\hline
{\cite{hu2023exploiting,hu2021ris}} & $\checkmark$ & $\times$ & $\times$ & $\times$ & $\times$ \\
\hline
{\cite{chen2025mris}} & \checkmark & $\checkmark$ & $\times$ & $\times$ & $\times$ \\
\hline
\cite{shui2025analysis} & \checkmark & $\times$ & $\times$ & $\times$ & \checkmark \\
\hline
{ \cite{amira_icc2026}} & \checkmark & \checkmark & $\times$ & $\times$ & $\times$ \\
\hline
\rowcolor{lightblue}
\textbf{Our work} & \checkmark & \checkmark & \checkmark & \checkmark & \checkmark \\
\hline
\end{tabular}
}
\vspace{2mm}
\raggedright
\checkmark: Explicitly addressed; $\times$: Not addressed.
\label{comparison_table}
\end{table}
 \subsection{Related Work} 
Recent studies have emphasized the risks of illegal RIS deployment by demonstrating how RISs can stealthily manipulate the wireless environment to compromise the security and stability of entire networks through eavesdropping or jamming attacks. For instance, in  \cite{hu2023exploiting}, an RIS leakage attack is proposed, in which the attacker manipulates the generated keys between the legitimate ends in physical-layer secret key generation (PL-SKG) systems. Specifically, alternating the RIS reflection coefficients between all 0s and 1s causes periodic attenuation in the received signal strength at legitimate ends and results in predictable secret key bits. To mitigate this attack, a countermeasure based on dynamic private pilots is introduced, which significantly reduces the success probability of the RIS leakage attack. Moreover, the threat of a man-in-the-middle RIS, a malicious node capable of poisoning legitimate channels and compromising shared secret keys, is investigated in \cite{wei2025explainable}. An explainable adversarial learning framework for PL-SKG is introduced to mitigate such attacks, even when the adversary has knowledge of the feature generation mechanism. In \cite{hu2021ris}, an RIS-assisted manipulating attack is introduced, which reduces wireless channel reciprocity by rapidly altering the RIS reflection coefficients during the uplink and downlink channel probing phases in orthogonal frequency division multiplexing systems.

On the jamming front, the work in \cite{rivetti2024malicious} highlights how an RIS can act as a silent jammer, disrupting legitimate transmissions without emitting any signals, which renders detecting such an attack challenging. Similarly, \cite{de2024malicious} investigated an RIS-assisted interference attack against multiple users in massive multiple-input multiple-output systems, where the malicious M-RIS optimizes its reflection coefficients to maximize interference without requiring knowledge of the legitimate users' \ac{CSI}. Moreover, the work in \cite{lyu2020irs,huang2023illegal} demonstrates that a malicious RIS can intentionally manipulate the wireless channel to degrade legitimate communications by destructively combining reflected signals or reducing beamforming orthogonality, resulting in severe interference without requiring CSI. 

{Beyond jamming and eavesdropping, a malicious RIS can be used to deceive the receiver. Since the observations at the receiver depend on the reflection coefficients and on the location of the RIS, an adversary that controls an RIS can shape the observations used for estimation, key generation, and authentication. In~\cite{wang2024intelligent}, an RIS mounted on a target redirects the probing signal of an unauthorized radar toward clutter, so that this radar obtains a deceptive angle-of-arrival estimate. Similarly, the work in~\cite{shui2025analysis} showed that a malicious RIS with an adjustable delay unit and a periodic time-varying phase profile can spoof the sensing outputs of a roadside unit in a vehicular ISAC system. The RIS creates a false echo whose Doppler shift lies in a feasible set determined by the number of RIS elements, the beam direction, and the phase-update interval of the RIS. The false echo biases the velocity estimate and the angle-of-departure estimate, while a reinforcement-learning policy keeps the spoofed trajectory consistent with kinematic constraints. Detection is then performed on the sensed trajectory using signal-temporal-logic formulas learned from normal trajectories. In contrast to these works, in which the malicious RIS falsifies what the receiver senses about a target, the M-RIS considered in this paper falsifies who reflects the signal, by impersonating the identity of a legitimate RIS.}

Nonetheless, existing works predominantly focus on passive jamming, eavesdropping, and the spoofing of sensed target parameters, while the impersonation of a legitimate RIS identity, and hence the detection and identification of unauthorized RISs at the physical layer, remains largely unexplored. {This gap is particularly pronounced in spoofing scenarios where the adversary emulates legitimate propagation characteristics, which makes it difficult to distinguish malicious entities from legitimate ones.}

Furthermore, since illegitimate devices are uncooperative by nature, their channel characteristics cannot be observed during training. As a result, PHY-layer authentication schemes must operate in a one-class learning regime without access to adversarial samples. 
The work in \cite{senigagliesi2020comparison} addresses this constraint by comparing one-class nearest-neighbor (OCNN) and support vector machine classifiers with statistical hypothesis testing for channel-based PHY layer authentication and demonstrates that one-class classifiers achieve lower missed detection probability when the attacker channel has low spatial correlation with the legitimate one. Building on this direction, generative artificial intelligence has emerged as a more powerful candidate by additionally synthesizing realistic adversarial channel samples during training \cite{celik2024dawn,meng2026generative,van2024generative,zhao2024generative}. For instance, the authors of \cite{germain2020physical} propose the use of \ac{CSI} and \ac{GAN}, which consist of a generator that creates synthetic samples and a discriminator that distinguishes between real and generated samples, to authenticate devices in multiple-input multiple-output communication systems. Moreover, the work in \cite{roy2019rfal} proposes the radio frequency adversarial learning framework, which leverages GANs in-phase/quadrature imbalance to detect rogue RF transmitters. After eliminating rogue transmitters, convolutional neural network, deep neural network, and recurrent neural network models are used to classify trusted transmitters based on their RF fingerprints.

Along similar lines, the work in \cite{senigagliesi2023autoencoder} proposes a sparse autoencoder trained exclusively on legitimate unmanned aerial vehicle channel frequency responses and micro-Doppler signatures. Similarly, the work in \cite{xie2024novel} integrates an autoencoder with a Wasserstein generative adversarial network (WGAN) for spoofing attack detection. 

Although GAI-based methods have shown promising performance for physical-layer transmitter authentication, they are not designed for M-RIS spoofing attacks. Among the few studies targeting this problem, \cite{chen2025mris} presents a codebook-based spoofing detection framework that embeds dynamic Walsh-code-permuted random keys into the RIS phase codebook to generate distinguishable beamspace signatures for legitimate and malicious RISs. In our conference version~\cite{amira_icc2026}, we introduced a conditional GAN (cGAN)-based framework in which a U-Net generator conditioned on the received pilot signals synthesizes attack-like cascaded CSI, and showed that a lightweight convolutional discriminator trained against these samples can detect a single M-RIS without access to real attacker data.

Despite these advances, existing GAI-based PLA schemes, including our conference version~\cite{amira_icc2026}, leave several challenges open. First, these schemes are limited to binary authentication and cannot verify which L-RIS an observed channel belongs to, although a successful impersonation produces a channel close to that of the targeted L-RIS. Identifying the L-RIS then requires a separate classifier, which increases model complexity. Second, the binary head of an adversarially trained discriminator is driven toward $1/2$ at the equilibrium, which makes its raw output unreliable as an authentication score. Third, only a single attacker is considered, and colluding M-RISs that jointly impersonate several L-RISs are not addressed. Finally, the black-box nature of these models hides which CSI entries drive the authentication decision, which reduces confidence in security-critical deployments and gives no guidance on how far the discriminator can be compressed. As summarized in Table~\ref{comparison_table}, no existing approach jointly provides M-RIS detection, L-RIS identification, scalability to colluding attackers, and explainability. \footnote{{This paper extends our prior conference work~\cite{amira_icc2026} by introducing multi-class RIS identity classification, scalable multi-attacker evaluation, and DeepSHAP-based model compression.}}

\subsection{Main Contributions} \label{sec:contributions}

To address these challenges, this paper proposes a scalable, explainable PLA framework based on an auxiliary classifier generative adversarial network (ACGAN). The proposed framework jointly performs M-RIS spoofing detection and L-RIS identification within a unified architecture to enable reliable authentication in networks with multiple legitimate and malicious RIS deployments. The main contributions are summarized as follows.

\begin{itemize}
\item We propose a PLA framework where the generator $\mathcal{G}_\psi$, conditioned on the received pilot signals, a latent noise vector, and the label of the impersonated L-RIS, synthesizes diverse attack-like cascaded CSI realizations for every enrolled L-RIS. This enables the discriminator $\mathcal{D}_\phi$ to learn a robust decision boundary without any real M-RIS data and without prior knowledge of the attacker geometry, reflection coefficients, or strategy.

\item We propose a two-phase training protocol that separates adversarial learning from authentication and converts the trained discriminator into an authenticator without compromising the representations acquired during adversarial training.

\item The discriminator is implemented as a dual-head classifier that simultaneously performs binary detection of M-RIS ($\mathcal{D}_\phi^{\mathrm{bin}}$) and multi-class identification of the active L-RIS index among deployed entities ($\mathcal{D}_\phi^{\mathrm{cls}}$). Both heads share a single backbone, therefore identification requires only one additional output head instead of a separate network. We further propose a GAN-based dual-head identity authentication (GDIA) score that jointly enforces legitimacy and identity verification, such that spoofing either head alone is insufficient to gain access.

\item Authentication performance is assessed under both single-attacker impersonation and colluding attacks that jointly impersonate multiple L-RIS identities. The proposed scheme achieves $97.0\%$ binary detection accuracy against a single active attacker, degrading to $88.0\%$ under five-attacker collusion, and reaches $99.74\%$ multi-class L-RIS identification accuracy.

\item DeepSHAP is integrated into both discriminator heads to identify the most informative cascaded CSI entries for authentication and to guide the selection of a reduced set of CSI entries. Simultaneously, the widths of the convolutional and fully connected layers are reduced to construct two compressed discriminator variants,  which reduces the number of parameters and the computational complexity. Under moderate compression, the proposed model retains most of the authentication performance of the original discriminator while using only $48.8\%$ of the cascaded CSI entries and $46.4\%$ of the original parameter count. Under more aggressive compression, the model requires only $6.1\%$ of the cascaded CSI entries and $9.8\%$ of the original parameters, while incurring an average authentication performance degradation of only $12.6\%$ across the evaluated M-RIS attack sources.

\end{itemize}
\begin{table}[t]
\footnotesize
\centering
\caption{Summary of Notations}
\begin{tabular}{@{}l l@{}}
 \toprule
\textbf{Symbol} & \textbf{Description} \\
\midrule
$\mathcal{L}$, $\mathcal{M}$ & Sets of L-RISs and M-RISs \\
$N_R$, $N_B$ & Total number of RIS elements / BS antennas \\
$\mathbf{G}^{k}$ & RIS$^{k}$ $\to$ BS channel \\
$\mathbf{h}_{u}^{k}$ & UE$^{u}$ $\to$ RIS$^{k}$ channel \\
$\mathbf{H}_{u}^{k}$ & Overall cascaded channel  \\
$L_g$, $L_r$ & Number of BS--RIS / UE--RIS paths \\
$\alpha_{\ell_g}^{k}$, $\alpha_{\ell_r}^{u,k}$ & Complex path gains of the BS--RIS / UE--RIS paths \\
$\phi_{\ell_g}^{k}$ & AoA at the BS \\
$\gamma_{\ell_g}^{\mathrm{out},k}$, $\gamma_{\ell_r}^{\mathrm{in},k}$, $\gamma^{k}$ & AoD toward the BS, AoA from the UE, effective RIS angle \\
$\tau$, $\mathbf{X}_u$ & Pilot length / sensing matrix \\
$\boldsymbol{\Theta}^m$ & Reflection configuration of M-RIS$^m$ \\
$\ell_m$ & L-RIS targeted by M-RIS$^m$ \\
$\mathcal{I}^m_{\mathrm{adv}}$, $\mathcal{K}^m$ & Side-information / target-channel knowledge of M-RIS$^m$ \\
$\rho_m$ & Channel-knowledge level of M-RIS$^m$ \\
$\mathcal{M}_c$ & Colluding subset of M-RISs \\
$\mathcal{G}_{\psi}$, $\mathcal{D}_{\phi}$ & Generator / discriminator \\
$s_{\mathrm{bin}}$, $\mathbf{s}_{\mathrm{cls}}$ & Binary authenticity score / identity probability vector \\
$s_A$, $\gamma$, $\eta_{\mathrm{A}}$ & GDIA score, identity weight, decision threshold \\
$N_{\mathrm{obs}}$ & Number of fused observations \\
$\boldsymbol{\xi} \in \mathbb{R}^{M_{\mathrm{f}}}$ & Vectorized cascaded CSI tensor (DeepSHAP input) \\
$M_{\mathrm{f}}$ & Total number of CSI features \\
$\xi_i$ & $i$-th CSI feature \\
$\ell$ & Legitimate class index \\
$\mathcal{S}_{\mathrm{B}}$ & Background reference set for DeepSHAP \\
$\mathcal{S}_{\mathrm{T}}$ & Test set for DeepSHAP \\
$\mathcal{S}_{\mathrm{T}}^{\mathrm{leg}}$, $\mathcal{S}_{\mathrm{T}}^{\mathrm{mal}}$ & Legitimate / malicious subsets of $\mathcal{S}_{\mathrm{T}}$ \\
$\psi_i^{d,\mathrm{bin}}$ & Local SHAP attribution, binary head \\
$\psi_{i,\ell}^{d,\mathrm{cls}}$ & Local SHAP attribution, classification head \\
$\bar{\psi}_i^{\mathrm{bin}}$, $\bar{\psi}_i^{\mathrm{cls}}$ & Mean absolute SHAP value per head \\
$\bar{\psi}_i$ & Fused global importance score \\
$\delta$ & Feature selection threshold \\
$\mathcal{Z}_{\mathrm{SHAP}}(\delta)$ & Retained feature index set \\
$\boldsymbol{\xi}_S$ & Selected feature subset \\
$\widetilde{M}_{\mathrm{f}}$ & Number of selected features \\
\bottomrule
\end{tabular}
\label{notation_table}
\end{table}
\subsection{Notation and Paper Organization}
Bold uppercase $\mathbf{A}$, bold lowercase $\mathbf{a}$, and non-bold letters $A, a$ denote matrices, column vectors, and scalar values, respectively. $\|\cdot\|_F$ is the Frobenius norm, $(\cdot)^{\mathsf{T}}$ and $(\cdot)^{\mathsf{H}}$ denote the transpose and Hermitian operators, respectively. $\mathbb{C}^{M \times N}$ denotes the space of $M \times N$ complex-valued matrices. $\|\mathbf{a}\|$ denotes the $\ell_2$-norm of vector $\mathbf{a}$ and $|a|$ is the modulus of scalar $a$. The remaining key mathematical notations are summarized in Table~\ref{notation_table}.
The remaining sections of this paper are organized as follows: Section~\ref{Sec:system_model} presents the system model of a distributed RIS-assisted multiple-input single-output (MISO) system under an M-RIS attack. Subsequently, Section~\ref{sec:proposed} introduces the proposed authentication framework, followed by the model interpretability analysis in Section~\ref{sec:DeepSHAP}. The simulation results and analysis 
are provided in Section~\ref{Sec:simulation}. Finally, Section~\ref{Sec:conclusion} presents the conclusion and directions for future work.
\section{System Model} \label{Sec:system_model}
\begin{figure}[t]
\centering
\includegraphics[width=0.97\columnwidth]{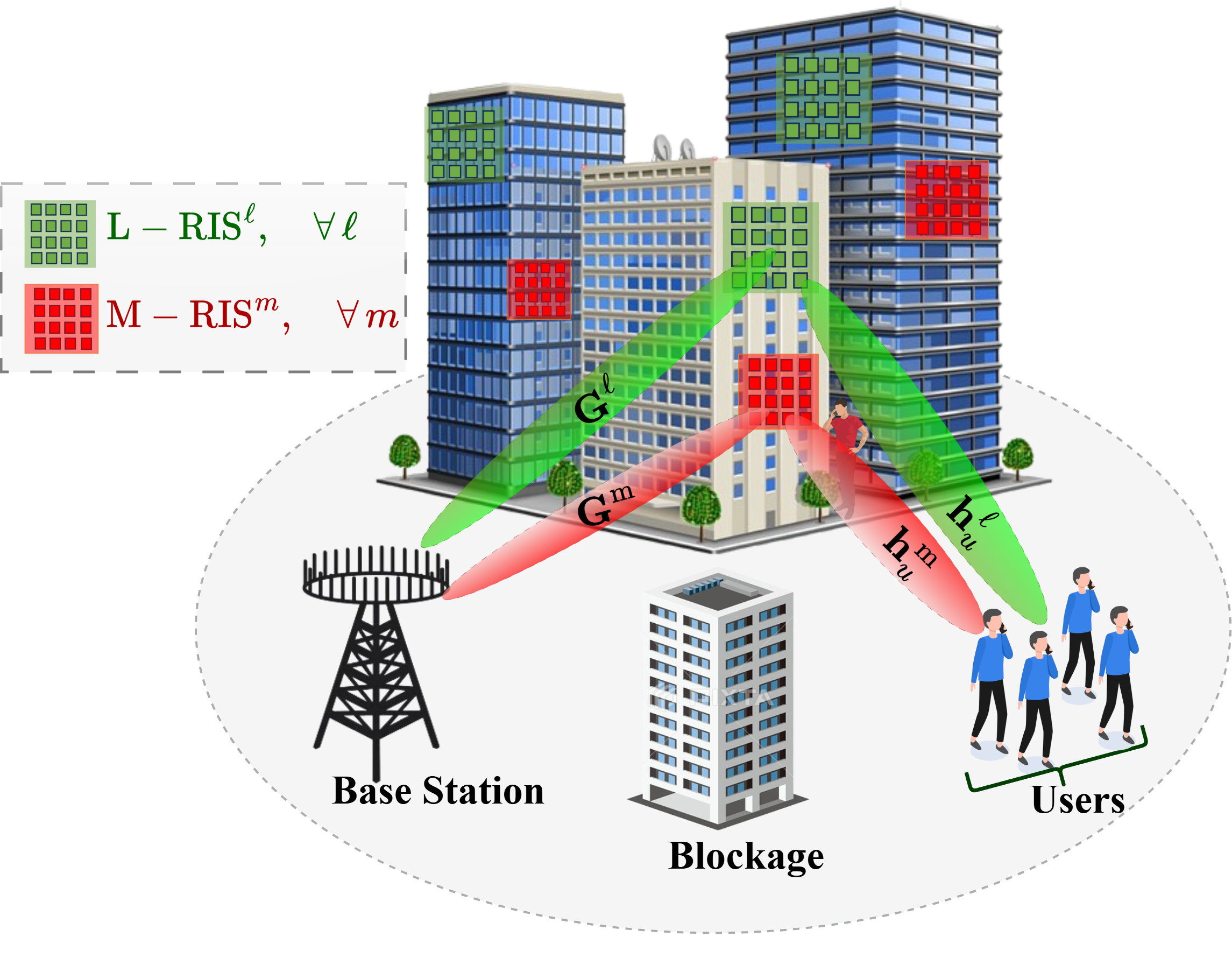}
\caption{Distributed uplink RIS system under M-RIS spoofing.}\label{fig:system}
\end{figure}

Consider an uplink distributed RIS-assisted MISO communication system comprising L legitimate RIS entities indexed by $\mathcal{L} = \{1, \dots,\ell,\dots $L$\}$ and M potential M-RISs indexed by $\mathcal{M} = \{1, \dots,m, \dots, $M$\}$, as illustrated in Fig.~\ref{fig:system}. For notational convenience, we denote the full RIS set as $\mathcal{K} = \mathcal{L} \cup \mathcal{M}$ and use $k \in \mathcal{K}$ whenever a statement applies to both legitimate and malicious entities. In particular, the base station (BS) is equipped with $N_B$ receive antennas, the RISs are equipped with $N_{R}$ reflecting elements, and each $u \in \mathcal{U} = \{1,\dots,\mathrm{U}\}$ user equipment (UE) has a single transmit antenna. 

\subsection{Channel Model} \label{Sec:channel_model}
The RIS$^{k}$ $\to$ BS channel $\mathbf{G}^{k} \in \mathbb{C}^{N_B \times N_R}$ is defined as
\cite{heath2016overview}
\begin{equation} \label{eq:G_channel}
    \mathbf{G}^{k} = \sqrt{\frac{N_B N_R}{L_g}}
    \sum_{\ell_g=1}^{L_g} \alpha_{\ell_g}^{k}\,
    \mathbf{a}_{B}\!\left(\phi_{\ell_g}^{k}\right)
    \mathbf{a}_{R}^{\mathrm{H}}\!\left(\gamma_{\ell_g}^{\mathrm{out},k}\right), 
\end{equation} 
and the $\mathrm{UE}^{u} \to \mathrm{RIS}^{k}$ channel $\mathbf{h}_{u}^{k} \in \mathbb{C}^{N_R \times 1}$ is given as
\begin{equation} \label{eq:h_channel} 
    \mathbf{h}_{u}^{k} = \sqrt{\frac{N_R}{L_r}}
    \sum_{\ell_r=1}^{L_r} \alpha_{\ell_r}^{u,k}\,
    \mathbf{a}_{R}\!\left(\gamma_{\ell_r}^{\mathrm{in},k}\right),
\end{equation} 
where $L_g$ and $L_r$ denote the number of paths on the BS-RIS$^{k}$ and UE$^{u}$-RIS$^{k}$ links, respectively; $\alpha_{\ell_g}^{k}$ and $\alpha_{\ell_r}^{u,k}$
are the complex path gains; $\mathbf{a}_{R}(\cdot) \in \mathbb{C}^{N_R \times 1}$ and $\mathbf{a}_{B}(\cdot) \in \mathbb{C}^{N_B\times 1}$ are the array steering vectors at the RIS and BS sides, respectively; $\phi_{\ell_g}^{k}$ is the angle of arrival (AoA) at the BS; $\gamma_{\ell_g}^{\mathrm{out},k}$ is the angle of departure (AoD) at $\mathrm{RIS}^{k}$ toward the BS; and $\gamma_{\ell_r}^{\mathrm{in},k}$ is the AoA at $\mathrm{RIS}^{k}$ from the UE. The BS and RIS steering vectors are given by
\begin{equation} \label{eq:a_bs} 
    \mathbf{a}_{B}(\phi) = \frac{1}{\sqrt{N_B}}
    \left[1,\,\dots,\,e^{j 2\pi \frac{d}{\lambda}(N_B-1)\sin(\phi)}\right]^{\mathsf{T}},
\end{equation}
\begin{equation} \label{eq:a_ris} 
    \mathbf{a}_{R}(\gamma) = \frac{1}{\sqrt{N_R}}
    \left[1,\,\dots,\,e^{j 2\pi \frac{d}{\lambda}(N_R-1)\sin(\gamma)}\right]^{\mathsf{T}},
\end{equation}
where $\lambda$ is the wavelength and $d = \lambda/2$ is the element spacing. The cascaded UE$^{u}$ $\to$ RIS$^{k}$ $\to$ BS channel is defined as
\begin{equation} \label{eq:H_cascaded_def} 
    \mathbf{H}_{u}^{k} \triangleq \mathbf{G}^{k} \operatorname{diag}(\mathbf{h}_{u}^{k}) \in \mathbb{C}^{N_B \times N_R}.
\end{equation} 
By substituting \eqref{eq:G_channel} and \eqref{eq:h_channel} in \eqref{eq:H_cascaded_def}, $\mathbf{H}_{u}^{k}$ is further explicitly expressed as  
\begin{equation} \label{eq:H_cascaded} 
    \mathbf{H}_{u}^{k} = \sqrt{\frac{N_B N_R}{L_g L_r}}
    \sum_{\ell_g=1}^{L_g} \sum_{\ell_r=1}^{L_r}
    \alpha_{\ell_g}^{k}\, \alpha_{\ell_r}^{u,k}\,
    \mathbf{a}_{B}\!\left(\phi_{\ell_g}^{k}\right)
    \mathbf{a}_{R}^{\mathrm{H}}\!\left(\gamma^{k}\right),
\end{equation}
where $\gamma^{k} \triangleq \gamma_{\ell_g}^{\mathrm{out},k} + \gamma_{\ell_r}^{\mathrm{in},k}$
is the effective RIS angle and the total number of resolvable paths
through $\mathrm{RIS}^{k}$ is $L_g L_r$.
\subsection{Received Signal} \label{Sec:rec_sigal}
During the uplink channel estimation phase, each UE$^{u}$ transmits $\tau$ pilot symbols $\mathbf{s}_u=[s_{u,1},\dots,s_{u,\tau}]\in\mathbb{C}^{1\times\tau}$ with $\mathbb{E}\{|s_{u,t}|^2\}=P_t$, where $P_t$ is the average pilot power, while the RIS applies the reflection-training vector $\mathbf{v}_t\in\mathbb{C}^{N_R\times 1}$ in the $t$-th slot, $t\in\{1,\dots,\tau\}$, as specified by the reflection-training protocol~\cite{abdallah2022ris}. The signal received at the BS via RIS$^{k}$ in the $t$-th slot is
{
\begin{equation}
\mathbf{y}_{u,t}^{k}=\mathbf{G}^{k}\operatorname{diag}(\mathbf{v}_t)\,\mathbf{h}_{u}^{k}\,s_{u,t}+\mathbf{n}_t
=\mathbf{H}_{u}^{k}\,\mathbf{v}_t\,s_{u,t}+\mathbf{n}_t,
\label{eq:received_slot}
\end{equation}
Stacking the $\tau$ slots,}
the aggregated received pilot observation $\mathbf{Y}_{u}^{k} \in \mathbb{C}^{N_B \times \tau}$ at the BS via RIS$^{k}$ is given as
\begin{equation} \label{eq:received_compact} 
    \mathbf{Y}_{u}^{k} \;=\; \mathbf{H}_{u}^{k}\, \mathbf{X}_u \;+\; \mathbf{N_w},
\end{equation} 
where $\mathbf{X}_u=[\mathbf{v}_1 s_{u,1},\dots,\mathbf{v}_\tau s_{u,\tau}]\in\mathbb{C}^{N_R\times\tau}$ is the sensing matrix that combines the UE pilots with the RIS reflection-training patterns and is known at the BS, and $\mathbf{N_w} \in \mathbb{C}^{N_B \times \tau}$ is the AWGN matrix with i.i.d.\ entries $\mathcal{CN}(0, \sigma_w^{2})$. 
The observation $\mathbf{Y}_{u}^{k}$ encapsulates the spatial and temporal channel characteristics unique to each RIS$^{k}$. During authentication, these received pilots serve as distinctive fingerprints used to infer whether the observed cascaded channel originates from an L-RIS$^{\ell}$ or an M-RIS$^{m}$.
\subsection{Attack Model}
\label{Sec:attack_model}
\begin{figure*}[t]
    \centering
\includegraphics[width=0.99\textwidth]{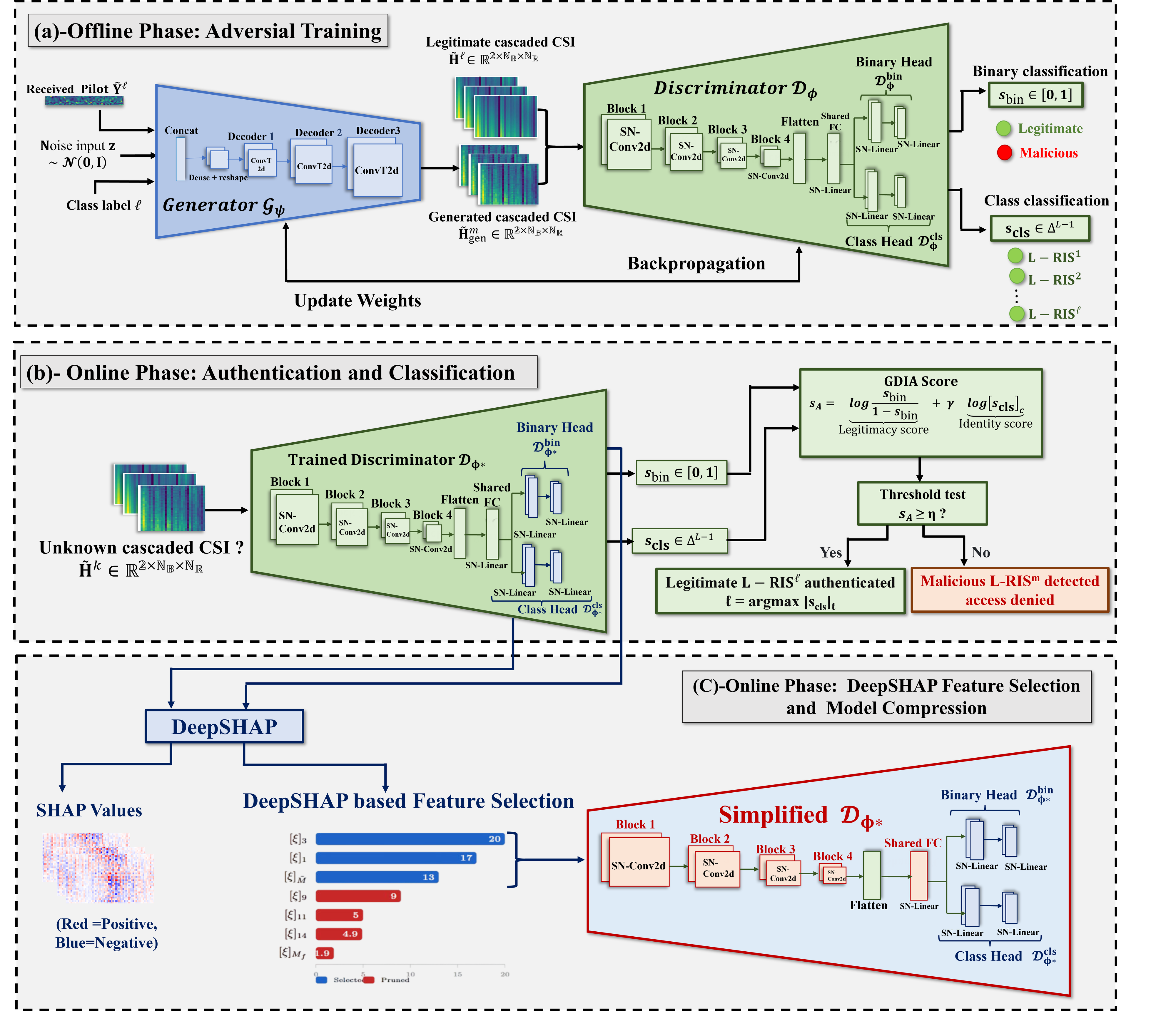}  
    \caption{{Proposed conditional ACGAN} framework for M-RIS detection: (a)~offline adversarial training, (b)~online authentication, and (c) DeepSHAP-guided discriminator compression.}
    \label{fig:xai-gan}
\end{figure*}
The system illustrated in Fig.~\ref{fig:system} is vulnerable to an M-RIS spoofing attack, in which an adversary covertly deploys one or more M-RISs within the BS coverage area. Specifically, the M-RIS attempts to eavesdrop on sensitive information and impersonate the L-RIS nodes without active transmission. Unlike conventional attacks, an M-RIS passively reflects legitimate UE pilots, which makes it challenging for the BS to discriminate whether the observed signal originates from an L-RIS$^{\ell}$, or from an M-RIS$^m$.
{
The reflection of $\mathbf{X}_u$ by M-RIS$^m$ is determined by a diagonal configuration
\begin{equation}
\boldsymbol{\Theta}^m=\mathrm{diag}\big(\theta^m_1,\dots,\theta^m_{N_R}\big),\quad \theta^m_n=\beta^m_n e^{j\varphi^m_n},\ \beta^m_n\le 1,
\label{eq:Theta}
\end{equation}
so that the BS observes $\mathbf{Y}^m_u=\mathbf{H}^m_u\boldsymbol{\Theta}^m\mathbf{X}_u+\mathbf{N}_w$, where $\boldsymbol{\Theta}^m$ is a fixed configuration applied on top of the reflection-training patterns $\mathbf{v}_t$ in $\mathbf{X}_u$, and $\mathbf{H}^m_u$ follows~\eqref{eq:H_cascaded_def}. Hence, the BS estimates the effective cascaded channel $\mathbf{H}^m_u\boldsymbol{\Theta}^m$ instead of $\mathbf{H}^m_u$.

To launch the attack, M-RIS$^m$ selects a target L-RIS$^{\ell_m}$, $\ell_m\in\mathcal{L}$, and relies on the side-information given as
\begin{equation}
\mathcal{I}^m_{\mathrm{adv}}=\big\{\mathcal{I}_{\mathrm{sys}},\ \ell_m,\ {\boldsymbol{\Theta}^m,\ \mathcal{K}^m}\big\},
\label{eq:Iadv}
\end{equation}
where $\mathcal{I}_{\mathrm{sys}}$ collects the public system parameters, {that is}, the carrier frequency $f_c$, the pilot length $\tau$ and orthogonal pilot structure, the frame timing, the reflection-training protocol, and the BS location $\mathbf{p}_{B}$, and {$\mathcal{K}^m$ denotes the knowledge of the target cascaded channel $\mathbf{H}^{\ell_m}_u$.

A blind M-RIS (Tier~0) has $\mathcal{K}^m=\emptyset$, so that its cascaded channel follows~\eqref{eq:H_cascaded_def} at its own location, independently of $\mathbf{H}^{\ell_m}_u$. An M-RIS with partial channel knowledge (Tier~1) exploits $\mathcal{K}^m$ to resemble its target, modeled as
\begin{equation}
\mathbf{H}^m_u=\rho_m\,\mathbf{H}^{\ell_m}_u+\sqrt{1-\rho_m^2}\,\mathbf{H}^{m,\mathrm{geo}}_u,
\label{eq:tier1}
\end{equation}
where $\mathbf{H}^{m,\mathrm{geo}}_u$ follows~(5) at the M-RIS location, and $\rho_m\in[0,1)$ is the knowledge level, with $\rho_m=0$ recovering Tier~0.}

An impersonation attempt by M-RIS$^m$ is successful if the BS accepts its observation as legitimate and identifies it as L-RIS$^{\ell_m}$.
}
The M-RIS attack can operate in two strategies as follows 
\begin{itemize}

     \item \textbf{Strategy~I:} a single M-RIS$^m$ impersonates one L-RIS$^{\ell_m}$. It may act as a blind attacker (Tier~0) or with partial knowledge of the target channel (Tier~1), which it can exploit, for example by adapting $\boldsymbol{\Theta}^m$, so that its cascaded channel resembles the legitimate distribution through Eq.~\eqref{eq:tier1}, which renders the detection more challenging.

\item \textbf{Strategy~II:} a coordinated subset $\mathcal{M}_{c} \subseteq \mathcal{M}$ of M-RISs launches a multi-identity colluding attack to impersonate several L-RIS identities \footnote{A coherent colluding attack, in which several M-RISs target the same L-RIS and superimpose phase-synchronized reflections within the same training slot, requires capabilities beyond those considered in this work.}. Each M-RIS$^{m}$ targets an L-RIS$^{\ell_m}$ with its own knowledge tier, and a Tier~1 colluder adapts its configuration $\boldsymbol{\Theta}^m$ to its own target only. The coordination therefore lies in the choice of targets and in the number of colluders. Each colluder impersonates a different L-RIS and follows the reflection-training schedule of its own target. Hence, each observation at the BS originates from a single M-RIS.

Formally, each colluder selects its configuration from its own knowledge set only, that is, $\boldsymbol{\Theta}^m=f_m(\mathcal{I}_{\mathrm{sys}},\ell_m,\mathcal{K}^m)$, $m\in\mathcal{M}_c$. Since a single colluder $m_q\in\mathcal{M}_c$, unknown to the BS, reflects at each reflection-training instant $q$, the BS receives the interleaved observation stream
\begin{equation*}
\mathbf{Y}_{u,q}\sim p\big(\mathbf{Y}_{u,q}\mid\mathbf{H}_u^{m_q}\boldsymbol{\Theta}^{m_q}\big),\quad q=1,\dots,Q.
\end{equation*}
The colluding attack is successful if at least one colluder succeeds.
\end{itemize}
{
Consequently, the effective capabilities of the attacker are the channel-knowledge level $\rho_m$ of each M-RIS and the number of colluding M-RISs. {In both strategies, no prior knowledge of the M-RIS geometry, reflection coefficients $\boldsymbol{\Theta}^m$, or attack strategy is assumed at the BS.}
}

 \subsection{Problem Formulation and Solution Methodology} \label{Sec:problem_solution}

Upon receiving pilot observations $\mathbf{Y}_u^{k}$ from an unknown RIS$^{k}$ where $k \in \{\ell,m\}$, the BS aims to first determine whether the underlying cascaded channel corresponds to a legitimate L-RIS or M-RIS and second, upon confirmed legitimacy, identify the active RIS index. This constitutes the authentication task, formulated as a composite multiple hypothesis test as follows
\begin{equation} \small
\begin{cases}
\mathcal{H}_{0}: \mathbf{Y}_u^{\ell} \sim
    p\!\left(\mathbf{Y}_u^{\ell} \mid \mathbf{H}_u^{\ell}\right),
    & \ell \in \mathcal{L}, \quad \text{legitimate L-RIS},\\[6pt]
\mathcal{H}_{1}: \mathbf{Y}_u^{m} \sim
    p\!\left(\mathbf{Y}_u^{m} \mid \mathbf{H}_u^{m}\boldsymbol{\Theta}^{m}\right),
    & m \in \mathcal{M}, \quad \text{malicious M-RIS},
\end{cases}
\label{eq:hypothesis_multi}
\end{equation}
where $p(\mathbf{Y}_u^{k} \mid \mathbf{H}_u^{k})$ denotes the conditional distribution of the received pilots given the cascaded channel realization $\mathbf{H}_u^{k}$, and the M-RIS observation additionally depends on its configuration $\boldsymbol{\Theta}^m$ in~\eqref{eq:Theta}. The null hypothesis $\mathcal{H}_{0}$ is composite over the $L$ mutually exclusive L-RIS identities and corresponds to authentication success, whereas the alternative hypothesis $\mathcal{H}_{1}$ indicates an M-RIS spoofing attempt. 

Then, a discriminator $\mathcal{D}_{\phi}$ is trained to distinguish and identify legitimate channels 
$\tilde{\mathbf{H}}_u^{\ell} \in \mathbb{R}^{ 2 \times N_B \times N_R}$ \footnote{{Throughout this paper, $\tilde{\mathbf{A}}=[\Re(\mathbf{A}),\Im(\mathbf{A})] \in \mathbb{R}^{2 \times x \times y}$ denotes the real-valued tensor obtained by stacking the real and imaginary parts of a complex matrix $\mathbf{A} \in \mathbb{C}^{x \times y}$ along the first dimension.}} from generated or malicious counterparts, producing joint authenticity and identity scores as follows
\begin{equation}
\left(s_{\mathrm{bin}},\, s_{\mathrm{cls}}\right) = 
\mathcal{D}_{\phi}\!\left(\tilde{\mathbf{H}}_u^{k}\right),
\label{eq:discriminator_multi}
\end{equation}
where $s_{\mathrm{bin}} \in [0,1]$ is the binary authenticity score (legitimate vs.\ malicious) and $\mathbf{s}_{\mathrm{cls}} \in \Delta^{L-1}$ is the $L$-class identity probability vector. The 
observed channel is accepted as legitimate if $s_{\mathrm{bin}} \geq \eta_{\mathrm{bin}}$ where $\eta_{\mathrm{bin}}$ is a decision threshold, and the active L-RIS is identified as
\begin{equation} 
\hat{\ell} \;=\; \arg\max_{\ell \in \mathcal{L}} 
   \, [s_{\mathrm{cls}}]_{\ell}.
\label{eq:argmax_id}
\end{equation}

Ultimately, the objective is to optimize the network parameters $(\psi, \phi)$ via adversarial learning to minimize the overall misclassification probability. Within this framework, $\mathcal{D}_{\phi}$ acts dually as an authenticator and an identity classifier, while $\mathcal{G}_{\psi}$ functions as an adversarial regularizer and prevents $\mathcal{D}_\phi$ from overfitting to the legitimate channel distribution and {promotes robust generalization against unseen M-RIS entities.}
\section{Proposed Authentication Framework} \label{sec:proposed}
This section presents the proposed authentication framework for defending against M-RIS spoofing attacks. The framework is designed to jointly perform M-RIS detection and L-RIS identification within a unified architecture. As illustrated in Fig.~\ref{fig:xai-gan}, the proposed framework consists of three tightly coupled components: (i) a pilot-conditioned ACGAN that learns the distribution of legitimate cascaded CSI and synthesizes realistic attack-like channel realizations, (ii) a dual-head discriminator that simultaneously performs binary authentication and multi-class RIS identification, and (iii) a DeepSHAP-based feature attribution module that identifies the most influential CSI features driving the authentication decision and guides input dimensionality reduction for discriminator compression, which will be explained in section \ref{sec:DeepSHAP}. The remainder of this section first introduces the proposed ACGAN architecture, then formulates its optimization objective, its two-phase training procedure, and finally presents the overall authentication workflow deployed during the online operation.
\subsection{Proposed Auxiliary Classifier ACGAN}
Conventional GANs~\cite{goodfellow2014generative} train a generator $\mathcal{G}_{\psi}$ and a discriminator $\mathcal{D}_{\phi}$ through a minimax game. However, they do not natively support class-conditional generation, which is necessary when each L-RIS entity must be modeled individually. ACGAN~\cite{odena2017conditional} overcomes this limitation by conditioning $\mathcal{G}_{\psi}$ on both a latent noise vector $\mathbf{z}$ and a class label $\ell$, and by augmenting $\mathcal{D}_{\phi}$ with an auxiliary classification head. This head estimates a class probability vector in addition to the binary authenticity score.

Building upon the ACGAN framework, the proposed architecture introduces an additional pilot-conditioning input tailored to RIS authentication. Specifically, the generator $\mathcal{G}_{\psi}$ maps the conditioning tuple $(\mathbf{z},\,\ell,\,\tilde{\mathbf{Y}})$ to a synthetic cascaded CSI matrix $\tilde{\mathbf{H}}^{{m}}\in\mathbb{R}^{2\times N_B\times N_R}$, where $\tilde{\mathbf{Y}}\in\mathbb{R}^{2\times N_B\times\tau}$ denotes the received pilot tensor that anchors each generated realization to the observed propagation environment. On the discriminator side, $\mathcal{D}_{\phi}$ takes as input a real or synthetic CSI tensor $\tilde{\mathbf{H}}^{k}\in\mathbb{R}^{2\times N_B\times N_R}$ and produces two outputs through its dual heads. The binary head, $\mathcal{D}_{\phi}^{\mathrm{bin}}$, outputs a legitimacy score $s_{\mathrm{bin}}\in[0,1]$ indicating whether the input CSI is real or generated, while the auxiliary classification head, $\mathcal{D}_{\phi}^{\mathrm{cls}}$, predicts the identity of the transmitting RIS by producing a probability distribution over the $L$ L-RIS entities. The complete layer-by-layer configurations of $\mathcal{G}_{\psi}$ and $\mathcal{D}_{\phi}$ are summarized in Table~\ref{tab:ecacgan_arch}. Owing to its dual-head design and pilot-conditioned generator, the proposed ACGAN simultaneously learns the legitimate channel distribution and discriminative RIS-specific representations, which makes it well suited for the joint tasks of M-RIS detection and L-RIS identification without additional complexity and overhead.

\begin{table}[t] \footnotesize
\centering
\caption{{Proposed conditional ACGAN architecture}}
\label{tab:ecacgan_arch}
\renewcommand{\arraystretch}{1.2}
\resizebox{\columnwidth}{!}{%
\begin{tabular}{@{}ll@{}} 
\hline
\rowcolor{lightblue}\textbf{Layer} & \textbf{Configuration} \\ \hline
\rowcolor{lightblue!40}\multicolumn{2}{@{}c@{}}{\textbf{Generator $\mathcal{G}_{\psi}$ \;  input: $(\mathbf{z},\ell,\tilde{\mathbf{Y}})$ \; output: $\tilde{\mathbf{H}}^{m}\in\mathbb{R}^{2\times 64\times 64}$}} \\ \hline
Noise input               & $\mathbf{z}\sim\mathcal{N}(\mathbf{0},\mathbf{I})$ \\
Label embedding           & Embedding \\
Pilot encoder 1           & Linear + BN1d + ReLU \\
Pilot encoder 2           & Linear + BN1d + ReLU \\
Concat $[\mathbf{z}\|\mathbf{e}_{\ell}\|\mathbf{f}_{Y}]$ & — \\
Dense + reshape           & Linear + BN1d + ReLU \\
Decoder 1                 & ConvT2d($4{\times}4$, s=2, p=1) + BN2d + ReLU \\
Decoder 2                 & ConvT2d($4{\times}4$, s=2, p=1) + BN2d + ReLU \\
Decoder 3                 & ConvT2d($4{\times}4$, s=2, p=1) + BN2d + ReLU \\
Output conv               & Conv2d($3{\times}3$, s=1, p=1) + Tanh \\ \hline
\rowcolor{lightblue!40}\multicolumn{2}{@{}c@{}}{\textbf{Discriminator $\mathcal{D}_{\phi}$ \;  input: $\tilde{\mathbf{H}}^k\in\mathbb{R}^{2\times 64\times 64}$ \; output: $s_{\mathrm{bin}}$, $s_{\mathrm{cls}}$}} \\ \hline
Block 1                   & SN-Conv2d($4{\times}4$, s=2, p=1) + BN2d + LReLU + Drop2D($0.25$) \\
Block 2                   & SN-Conv2d($4{\times}4$, s=2, p=1) + BN2d + LReLU + Drop2D($0.25$)   \\
Block 3                   & SN-Conv2d($4{\times}4$, s=2, p=1) + BN2d + LReLU + Drop2D($0.25$)  \\
Block 4                   & SN-Conv2d($4{\times}4$, s=2, p=1) + LReLU \\
Flatten                   & — \\
Shared FC                 & SN-Linear + LReLU + Drop($0.4$) \\
Binary head $\mathcal{D}_{\phi}^{\mathrm{bin}}$ & SN-Linear + LReLU $\rightarrow$ SN-Linear + $\sigma$ \\
Class head $\mathcal{D}_{\phi}^{\mathrm{cls}}$  & SN-Linear + LReLU $\rightarrow$ SN-Linear \\ \hline
\multicolumn{2}{@{}p{8.5cm}@{}}{\scriptsize\textit{Note:} SN- = spectral normalization; BN1d/BN2d = 1D/2D batch normalization; LReLU = LeakyReLU; s = stride; p = padding.} \\
\end{tabular}%
}
\end{table}
\subsection{Objective Function} \label{sec:obj}
The objective of the proposed conditional ACGAN framework is to train the generator $\mathcal{G}_{\psi}$ to synthesize highly realistic cascaded channel matrices $\tilde{{\mathbf{H}}}_{\text{gen}}^{{m}} \in \mathbb{R}^{2 \times N_B \times N_R}$ that mimic unseen attack behaviors and appear indistinguishable from legitimate ones $\tilde{\mathbf{H}}^{{\ell}}$, thereby enhancing the discriminator’s ability to recognize and reject malicious channel matrices that were not available during training. This competitive interaction drives both networks to improve iteratively and eventually converge toward equilibrium. Moreover, the training of the proposed conditional ACGAN framework is governed by a composite loss function that integrates adversarial $\mathcal{L}_{\mathcal{D}_{\phi}}^{\mathrm{adv}}$, classification $\mathcal{L}_{\mathcal{D}_{\phi}}^{\mathrm{cls}}$, and reconstruction $\mathcal{L}_{\mathcal{G}_{\psi}}^{\mathrm{rec}}$ objectives.  The optimal network parameters $(\psi^{\star}, \phi^{\star})$ are obtained by separately solving
\begin{equation} \label{eq:total_obj} 
\phi^{\star} = \arg\min_{\phi}\; \mathcal{L}_{\mathcal{D}_{\phi}},
\qquad
\psi^{\star} = \arg\min_{\psi}\; \mathcal{L}_{\mathcal{G}_{\psi}},
\end{equation} 
where $\mathcal{D}_{\phi}$ and $\mathcal{G}_{\psi}$ total losses are given by
\begin{align} 
\mathcal{L}_{\mathcal{D}_{\phi}} &=
\mathcal{L}_{\mathcal{D}_{\phi}}^{\mathrm{adv}}
+ \lambda_{\mathrm{cls}}\,
\mathcal{L}_{\mathcal{D}_{\phi}}^{\mathrm{cls}},
\label{eq:d_total}
\\[2pt]
\mathcal{L}_{\mathcal{G}_{\psi}} &=
\mathcal{L}_{\mathcal{G}_{\psi}}^{\mathrm{adv}}
+ \lambda_{\mathrm{cls}}\,
\mathcal{L}_{\mathcal{G}_{\psi}}^{\mathrm{cls}}
+ \mathcal{L}_{\mathcal{G}_{\psi}}^{\mathrm{rec}}.
\label{eq:g_total}
\end{align} 
where $\mathcal{L}_{\mathcal{D}_{\phi}}^{\mathrm{adv}}$ is the adversarial loss that enforces binary discrimination between real and synthetic channels, given as follows
\begin{align} 
\mathcal{L}_{\mathcal{D}_{\phi}}^{\mathrm{adv}} &=
-\mathbb{E}_{\tilde{\mathbf{H}}^{\ell}}
\!\left[\log \mathcal{D}_{\phi}^{\mathrm{bin}}
(\tilde{\mathbf{H}}^{\ell})\right]
\notag \\
&\quad -\mathbb{E}_{\mathbf{z},\ell,\tilde{\mathbf{Y}}^{{\ell}}}
\!\left[\log\!\left(1-\mathcal{D}_{\phi}^{\mathrm{bin}}\!\left(
\mathcal{G}_{\psi}(\mathbf{z},\ell,\tilde{\mathbf{Y}}^{{\ell}})
\right)\right)\right],
\label{eq:d_adv}
\end{align} 
with $\mathcal{D}_{\phi}^{\mathrm{bin}}\in(0,1)$ denoting the binary 
authenticity head. On the other hand, the auxiliary classification loss $\mathcal{L}_{\mathcal{D}_{\phi}}^{\mathrm{cls}}$ enables multi-class L-RIS identification given as
\begin{align}
\mathcal{L}_{\mathcal{D}_{\phi}}^{\mathrm{cls}} &=
\mathbb{E}_{(\tilde{\mathbf{H}}^{{\ell}},\ell)}
\!\left[\mathcal{L}_{\mathrm{CE}}\!\left(
\mathcal{D}_{\phi}^{\mathrm{cls}}
(\tilde{\mathbf{H}}^{{\ell}}),\ell\right)\right]
\notag \\
&\quad +\mathbb{E}_{\mathbf{z},\ell,\tilde{\mathbf{Y}}^{{\ell}}}
\!\left[\mathcal{L}_{\mathrm{CE}}\!\left(
\mathcal{D}_{\phi}^{\mathrm{cls}}\!\left(
\mathcal{G}_{\psi}(\mathbf{z},\ell,\tilde{\mathbf{Y}}^{{\ell}})
\right),\ell\right)\right],
\label{eq:d_cls}
\end{align}
where $\mathcal{D}_{\phi}^{\mathrm{cls}}$ is the classification head, and $\mathcal{L}_{\mathrm{CE}}$ denotes the cross-entropy loss. Correspondingly, the generator adversarial loss penalizes failure to deceive the binary head given as
\begin{equation} 
\mathcal{L}_{\mathcal{G}_{\psi}}^{\mathrm{adv}} =
-\mathbb{E}_{\mathbf{z},\ell,\tilde{\mathbf{Y}}^{{\ell}}}
\!\left[\log \mathcal{D}_{\phi}^{\mathrm{bin}}\!\left(
\mathcal{G}_{\psi}(\mathbf{z},\ell,\tilde{\mathbf{Y}}^{{\ell}})
\right)\right],
\label{eq:g_adv} 
\end{equation} 
while the classification loss enforces class-consistent channel generation given as
\begin{equation}
\mathcal{L}_{\mathcal{G}_{\psi}}^{\mathrm{cls}} =
\mathbb{E}_{\mathbf{z},\ell,\tilde{\mathbf{Y}}^{{\ell}}}
\!\left[\mathcal{L}_{\mathrm{CE}}\!\left(
\mathcal{D}_{\phi}^{\mathrm{cls}}\!\left(
\mathcal{G}_{\psi}(\mathbf{z},\ell,\tilde{\mathbf{Y}}^{{\ell}})
\right),\ell\right)\right],
\label{eq:g_cls}
\end{equation}
and the reconstruction loss constrains the synthetic channel to its pilot-conditioned ground truth via a combined $L_1$ norm and MSE penalty as follows
\begin{equation}
\mathcal{L}_{\mathcal{G}_{\psi}}^{\mathrm{rec}} =
\lambda_{\text{recon}}\,\bigl\lVert
\mathcal{G}_{\psi}(\mathbf{z},\ell,\tilde{\mathbf{Y}}^{{\ell}}) - 
\tilde{\mathbf{H}}^{{\ell}}
\bigr\rVert_{1}
+\lambda_{\text{MSE}}\,\bigl\lVert
\mathcal{G}_{\psi}(\mathbf{z},\ell,\tilde{\mathbf{Y}}^{{\ell}}) - 
\tilde{\mathbf{H}}^{{\ell}}
\bigr\rVert_{2}^{2},
\label{eq:g_rec}
\end{equation}
which suppresses mode collapse and preserves channel structure, with loss weights $(\lambda_{\mathrm{cls}}, \lambda_{\mathrm{recon}}, \lambda_{\mathrm{MSE}}) = (1.0,\, 5.0,\, 2.0)$.

Within this alternating optimization scheme, $\mathcal{D}_\phi$ and $\mathcal{G}_\psi$ are adversaries with respect to $\mathcal{L}^{\mathrm{adv}}$, where $\mathcal{D}_\phi$ seeks to distinguish real CSI from generated samples while $\mathcal{G}_\psi$ attempts to fool it. In contrast, they cooperate with respect to $\mathcal{L}^{\mathrm{cls}}$, since both networks minimize the auxiliary classification loss on generated samples. Consequently, the adversarial component follows the classical GAN minimax game. According to \cite{goodfellow2014generative}, its equilibrium is reached if and only if the generated channel distribution matches the real channel distribution, i.e., $p_{\mathcal{G}}(\tilde{\mathbf{H}}_{\mathrm{gen}}^{m}) = p_{\mathrm{r}}(\tilde{\mathbf{H}}^{\ell})$. At this equilibrium, the optimal discriminator cannot distinguish generated from real samples and therefore satisfies
\begin{equation}
\mathcal{D}^{\mathrm{bin}}_{\phi^\star}(\tilde{\mathbf{H}}^{\ell})
=
\mathcal{D}^{\mathrm{bin}}_{\phi^\star}(\tilde{\mathbf{H}}_{\mathrm{gen}}^{m})
=
\frac{1}{2}.
\label{eq:nash}
\end{equation}
Substituting into the adversarial terms yields the reference values $\mathcal{L}^{\mathrm{adv}}_{\mathcal{D}_\phi^{\star}} = -2\log\tfrac{1}{2} = 2\ln 2 \approx 1.386, \mathcal{L}^{\mathrm{adv}}_{\mathcal{G}_\psi^{\star}} = -\log\tfrac{1}{2} = \ln 2 \approx 0.693, $ which characterize the theoretical Nash equilibrium of the adversarial game.

To resolve the inherent conflict between channel generation and authentication, we adopt the two-phase training protocol that decouples adversarial learning from authentication fine-tuning across two sequential phases as follows
\subsubsection{Phase 1: Adversarial GAN training} 
In \textbf{phase 1a}, $\mathcal{G}_{\psi}$ and $\mathcal{D}_{\phi}$ are jointly optimized under $\mathcal{L}_{\mathcal{D}_{\phi}}$ and $\mathcal{L}_{\mathcal{G}_{\psi}}$ for $E_{1a}$ epochs, followed by \textbf{phase 1b} distribution-alignment fine-tuning for $E_{1b}$ epochs at reduced learning rates to refine the quality of the generated cascaded channel matrices. This phase drives $\mathcal{G}_\psi$ toward $p_{\mathcal{G}} \approx p_r$ while the shared backbone of $\mathcal{D}_\phi$ accumulates discriminative feature representations, yet the resulting $\mathcal{D}_{\phi^{\star}}^{\mathrm{bin}} \approx \tfrac{1}{2}$ makes the binary head unsuitable for authentication.

\begin{algorithm}[t] 
\caption{Conditional ACGAN-Based RIS Authentication}
\label{alg:spyguard}
\footnotesize
\KwIn{Received pilot sequences $\tilde{\mathbf{Y}}^{{\ell}}(t)$, 
trained model $(\mathcal{G}_{\psi^{\star}}, 
\mathcal{D}_{\phi^{\star}})$, GDIA weight $\gamma$, 
decision threshold $\eta_{\mathrm{A}}$}
\KwOut{Authentication decision: 
\{Legitimate $\hat{\ell}$\,, Malicious\}}
\SetKwBlock{Stage}{}{end}
\Stage{\textbf{Stage 1: Initialization}}{
  Dataset collection and CSI acquisition protocol 
  with $\mathrm{L-RIS}^{\ell}$\;
  Estimate legitimate cascaded channels 
  using~\cite{abdallah2022ris,9839142}\;
  Reshape pilots and channels to tensors: 
  $\tilde{\mathbf{Y}}^{{\ell}}(t) \in 
  \mathbb{R}^{2 \times  N_B \times \tau }$ and 
  $\tilde{\mathbf{H}}^{{\ell}}(t) \in 
  \mathbb{R}^{2 \times N_B \times N_R }$\;
  Construct $\mathcal{D}_{\mathrm{set}} = 
  \{\tilde{\mathbf{Y}}^{{\ell}},\,
  \tilde{\mathbf{H}}^{{\ell}},\,\ell\}$ and split 
  into $\mathcal{D}_{\mathrm{train}}/
  \mathcal{D}_{\mathrm{test}}$\;
}
\Stage{\textbf{Stage 2: Offline Adversarial Training}}{
  \tcp{Phase 1a: Adversarial GAN training}
  \While{\textnormal{Phase~1a not converged} 
  $(e \leq E_{1a})$}{
    Sample minibatch 
    $(\tilde{\mathbf{Y}}^{{\ell}}, 
    \tilde{\mathbf{H}}^{{\ell}}, \ell) \in 
    \mathcal{D}_{\mathrm{train}}$\;
    Sample $\mathbf{z} \sim 
    \mathcal{N}(\mathbf{0}, \mathbf{I})$\;
    Generate $\tilde{\mathbf{H}}_{\mathrm{gen}}^{{m}} \leftarrow 
    \mathcal{G}_{\psi}(\mathbf{z}, \ell, 
    \tilde{\mathbf{Y}}^{{\ell}})$\;
    Compute $(s_{\mathrm{bin}}, \mathbf{s}_{\mathrm{cls}}) 
    \leftarrow \mathcal{D}_{\phi}
    (\tilde{\mathbf{H}}^{{\ell}})$ and 
    $\mathcal{D}_{\phi}(\tilde{\mathbf{H}}_\mathrm{gen}^{{m}})$\;
    Update $\mathcal{D}_{\phi}$ and $\mathcal{G}_{\psi}$   
    via~\eqref{eq:d_total} and~\eqref{eq:g_total} ;
  }
\tcp{Phase 1b: Distribution alignment fine-tuning}
\If{\textnormal{generated and real channel distributions 
are not aligned after Phase~1a}}{
  \For{$e = 1,\ldots,E_{1b}$}{
    Update $\mathcal{G}_{\psi^{\star}}$ and $\mathcal{D}_{\phi^{\star}}$ 
    with reduced learning rates {and R1 penalty} to refine 
    $p_{\mathcal{G}} \approx p_{\mathrm{r}}$\;
  }
}
  \tcp{Phase 2: Binary-head fine-tuning}
Freeze $\mathcal{G}_{\psi^{\star}}$, backbone of 
$\mathcal{D}_{\phi^{\star}}$, and 
$\mathcal{D}_{\phi^{\star}}^{\mathrm{cls}}$ in eval mode\;
\For{$e = 1,\ldots,E_{2}$}{
  Sample $\mathbf{z}\sim\mathcal{N}(\mathbf{0},\mathbf{I})$\;
  Generate $\tilde{\mathbf{H}}_\mathrm{gen} \leftarrow 
  \mathcal{G}_{\psi^{\star}}(\mathbf{z}, \ell, 
  \tilde{\mathbf{Y}}^\ell)$\;
  Fine-tune $\mathcal{D}_{\phi^{\star}}^{\mathrm{bin}}$ on 
  $\tilde{\mathbf{H}}^{\ell}$  and 
  $\tilde{\mathbf{H}}_{\mathrm{gen}}^{m}$  under BCE loss\;
}
\Stage{\textbf{Stage 3: Online Authentication}}{
  \At{\textnormal{time } $t+1$}{
    Receive unknown CSI $\tilde{\mathbf{H}}^{k}(t{+}1)$ 
    from RIS$^{k}$\;
    Compute $(s_{\mathrm{bin}},\,s_{\mathrm{cls}}) 
    \leftarrow \mathcal{D}_{\phi^{\star}}
    (\tilde{\mathbf{H}}^{k})$\;
    Compute $s_{A}$ via ~\eqref{eq:gdia}\;
    \BlankLine
    \eIf{$s_{A} \geq \eta_{\mathrm{A}}$}{
      \textbf{Decision:} Legitimate\;
      $\hat{\ell} \leftarrow \arg\max_{\ell \in 
      \mathcal{L}}\,[\mathbf{s}_{\mathrm{cls}}]_{\ell}$\;
      \Return L-RIS$^{\hat{\ell}}$ authenticated\;
    }{
      \textbf{Decision:} Malicious 
      M-RIS$^m$ detected\;
    }
  }
}
}
\end{algorithm}
\subsubsection{Phase 2: Binary-head fine-tuning} 
Although Phase~1 produces a discriminator with rich channel representations, its binary output becomes non-discriminative as the adversarial game approaches equilibrium. Therefore, Phase~2 repurposes the learned backbone for authentication by freezing $\mathcal G_\psi$, the shared convolutional backbone of $\mathcal D_\phi$, and the classification head $\mathcal D_\phi^{\mathrm{cls}}$, while fine-tuning only the binary authentication head $\mathcal D_\phi^{\mathrm{bin}}$ using newly generated cascaded channel samples for $E_2$ epochs. This decoupled optimization preserves the feature representations learned during adversarial training while specializing the binary head for reliable online authentication. The discriminator is deployed for online authentication as summarized in Algorithm~\ref{alg:spyguard}.


\subsection{Overall Authentication Workflow}
The framework operates in three sequential stages, as summarized in Algorithm~\ref{alg:spyguard}: initialization, offline adversarial training, and online authentication deployment. {In the initialization stage, the system performs the dataset collection process, where the BS and the L-RIS$^{\ell}$ cooperate to estimate the cascaded BS--L-RIS$^{\ell}$--UE channels using our previously developed deep learning-based estimation algorithm~\cite{abdallah2022ris}}.\footnote{This initialization stage is an enrollment procedure that is assumed to be trusted. It is performed during the initial deployment of the L-RIS network and repeated only when an L-RIS is re-enrolled, and each L-RIS is controlled by the BS through an authenticated control link.} {The estimated channels are then aggregated to construct a labeled dataset that captures the unique cascaded CSI signatures of the L-RIS$^{\ell}$, which serves as the foundation for training the proposed detection framework.}

During the offline training phase, $\mathcal{G}_{\psi}$ learns to map the preprocessed pilot tensor $\tilde{\mathbf{Y}}^{\ell}$, noise vector $\mathbf{z}$, and class label $\ell$ to realistic attack-like cascaded channel matrices $\tilde{{\mathbf{H}}}_{\mathrm{gen}}^{m}$, as illustrated in Fig.~\ref{fig:xai-gan}. 
Concurrently, $\mathcal{D}_{\phi}$ is trained to distinguish genuine channel matrices $\tilde{\mathbf{H}}^{\ell}$, which are labeled as ~$1$ from synthesized attack-like counterparts $\tilde{{\mathbf{H}}}_{\mathrm{gen}}^{m}$, which are
labeled as ~$0$ via its binary head, while its classification head identifies the active L-RIS index. 

Once training converges, $\mathcal{D}_{\phi^{\star}}$ is deployed for real-time authentication. At each observation instant, the BS extracts the cascaded CSI feature $\tilde{\mathbf{H}}^{k}$ using ~\cite{abdallah2022ris,9839142} from newly received pilot signals associated with an RIS$^{k}$ and feeds it into the trained discriminator module. Rather than relying solely on the binary head, we propose a GDIA score that jointly exploits both heads to verify channel authenticity and confirm the L-RIS identity $\ell$ simultaneously as
\begin{equation}
s_A(\tilde{\mathbf{H}}^k)=
\underbrace{\log\frac{s_{\mathrm{bin}}}{1-s_{\mathrm{bin}}}}_{\text{Legitimacy score}}
+\gamma\,
\underbrace{\max_{\ell\in\mathcal{L}}\log [s_{\mathrm{cls}}]_{\ell}}_{\text{Identity score}},
\label{eq:gdia}
\end{equation}
where $\gamma$ controls the relative contribution of the identity score to the overall authentication decision and the identity score quantifies how confidently the observed channel matches its closest L-RIS signature. Critically, an M-RIS$^m$ must simultaneously satisfy both the legitimacy check and the identity verification to achieve a high GDIA score. Specifically, an attacker that generates a cascaded CSI appearing authentic to the binary head (high $s_{\mathrm{bin}}$) yet does not closely resemble any single legitimate L-RIS signature will incur a strongly negative identity score, yielding an $s_{A}$ below the decision threshold $\eta_{\mathrm{A}}$. The received cascaded CSI is therefore accepted as legitimate only if $s_{A} \geq \eta_{\mathrm{A}}$, and the active L-RIS is identified using \eqref{eq:argmax_id}.

\begin{algorithm}[t] 
\caption{DeepSHAP-Based Feature Selection}
\label{alg:shap}
\footnotesize
\KwInput{trained heads $\mathcal{D}_{\phi^{\star}}^{\mathrm{bin}}(\boldsymbol{\xi})$, $\mathcal{D}_{\phi^{\star}}^{\mathrm{cls}}(\boldsymbol{\xi})$, background set $\mathcal{S}_{\mathrm{B}}$, test set $\mathcal{S}_{\mathrm{T}} = \mathcal{S}_{\mathrm{T}}^{\mathrm{leg}} \cup \mathcal{S}_{\mathrm{T}}^{\mathrm{mal}}$, threshold $\delta$}
\KwOutput{reduced feature subset $\boldsymbol{\xi}_S$}
\BlankLine
\textbf{Stage 1: Cascaded CSI feature importance ranking} \\
Instantiate DeepSHAP explainers for $\mathcal{D}_{\phi^{\star}}^{\mathrm{bin}}(\boldsymbol{\xi})$ and $\mathcal{D}_{\phi^{\star}}^{\mathrm{cls}}(\boldsymbol{\xi})$ using $\mathcal{S}_{\mathrm{B}}$\;
\For{each sample $d \in \mathcal{S}_{\mathrm{T}}$}{
    Compute local attribution $\psi_i^{d,\mathrm{bin}}$ for all $i$\;
}
\For{each sample $d \in \mathcal{S}_{\mathrm{T}}^{\mathrm{leg}}$}{
    Compute local attributions $\psi_{i,\ell}^{d,\mathrm{cls}}$ for all $i$, $\ell$\;
}
Aggregate $\bar{\psi}_i^{\mathrm{bin}}$ and $\bar{\psi}_i^{\mathrm{cls}}$ via ~\eqref{eq:global_impr_bin}--\eqref{eq:global_impr_cls}\;
Fuse: $\bar{\psi}_i \gets \max\left(\bar{\psi}_i^{\mathrm{bin}}, \bar{\psi}_i^{\mathrm{cls}}\right)$\;
$\boldsymbol{\pi} \gets \operatorname{argsort}\!\left([\bar{\psi}_1, \ldots, \bar{\psi}_{M_{\mathrm{f}}}], \text{ descending}\right)$\;
\BlankLine
\textbf{Stage 2: Top-ranked feature selection} \\
Compute the retained index set $\mathcal{Z}_{\mathrm{SHAP}}(\delta)$ via ~\eqref{eq:selection_shap}\;
Form $\boldsymbol{\xi}_S \gets \{\xi_i \mid i \in \mathcal{Z}_{\mathrm{SHAP}}(\delta)\}$\;
\Return $\boldsymbol{\xi}_S$
\end{algorithm}
\section{DeepSHAP-Based Feature Selection and Model Compression}\label{sec:DeepSHAP}
To interpret the proposed discriminator's decisions, DeepSHAP \cite{lundberg2017unified} is deployed as a post-hoc analysis layer on top of both trained heads, $\mathcal{D}_{\phi^{\star}}^{\mathrm{bin}}(\boldsymbol{\xi})$ and $\mathcal{D}_{\phi^{\star}}^{\mathrm{cls}}(\boldsymbol{\xi})$, where $\boldsymbol{\xi} \in \mathbb{R}^{M_{\mathrm{f}}}$ denotes the vectorized form of the cascaded CSI tensor $\tilde{\mathbf{H}}_u^{k}$ and $M_{\mathrm{f}}$ is the total number of CSI features obtained by flattening $\tilde{\mathbf{H}}_u^{k}$, to expose which entries of $\boldsymbol{\xi}$ drive the authentication decision and the identity classification, respectively. As depicted in Fig.~\ref{fig:xai-gan}, our proposed interpretability framework consists of two stages: (i) computing feature importance scores independently for the binary authentication and multi-class classification heads using DeepSHAP, followed by their fusion into a unified importance ranking, and (ii) selecting a reduced subset of informative CSI features based on the fused ranking.
In the first stage, two DeepSHAP explainers \cite{lundberg2020local} are utilized, one for the binary authentication head $\mathcal{D}_{\phi^{\star}}^{\mathrm{bin}}(\boldsymbol{\xi})$ and the other for the classification head $\mathcal{D}_{\phi^{\star}}^{\mathrm{cls}}(\boldsymbol{\xi})$, both using the same background dataset $\mathcal{S}_{\mathrm{B}}$. For each test sample $d \in \{1,\ldots,D_{\mathrm{test}}\}$ from the test set $\mathcal{S}_{\mathrm{T}}=\mathcal{S}_{\mathrm{T}}^{\mathrm{leg}}\cup\mathcal{S}_{\mathrm{T}}^{\mathrm{mal}}$ (containing both legitimate samples and malicious samples), the binary explainer assigns a Shapley value $\psi_i^{d,\mathrm{bin}}$ that quantifies the contribution of feature $\xi_i$ to the authentication decision. Likewise, the classification explainer is evaluated only on the legitimate subset $\mathcal{S}_{\mathrm{T}}^{\mathrm{leg}}$ and produces $\psi_{i,\ell}^{d,\mathrm{cls}}$, where $\ell$ denotes the L-RIS class, measuring the contribution of $\xi_i$ to the confidence of classifying the sample as the $\ell$-th RIS. The corresponding global feature importance scores are
\begin{figure}
    \centering
    \includegraphics[width=0.87\linewidth]{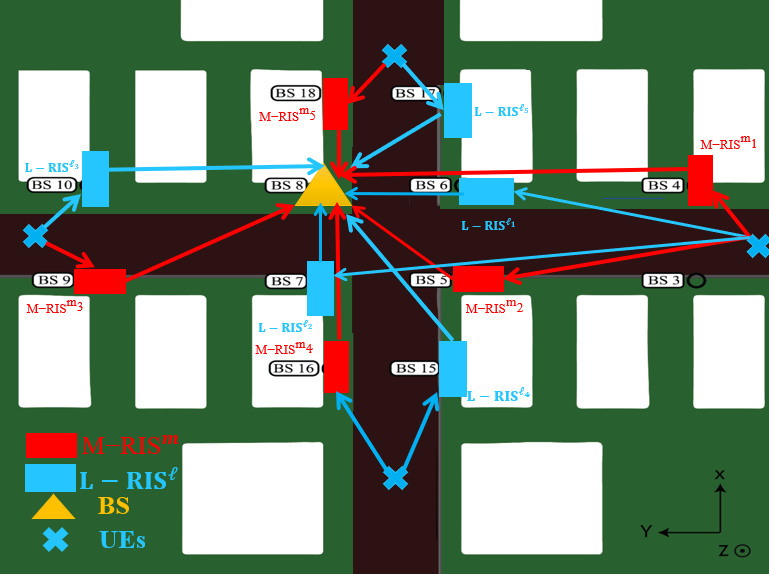}
    \caption{Dataset generation setup.}
    \label{fig:simsetup}
\end{figure}
\begin{equation} \label{eq:global_impr_bin} 
    \bar{\psi}_i^{\mathrm{bin}} = \frac{1}{|D_{\mathrm{test}}|} \sum_{d=1}^{|D_{\mathrm{test}}|} \left| \psi_i^{d,\mathrm{bin}} \right|,
\end{equation}
\begin{equation} \label{eq:global_impr_cls} 
    \bar{\psi}_i^{\mathrm{cls}} = \frac{1}{|\mathcal{S}_{\mathrm{T}}^{\mathrm{leg}}| \cdot L} \sum_{d \in \mathcal{S}_{\mathrm{T}}^{\mathrm{leg}}} \sum_{\ell=1}^{L} \left| \psi_{i,\ell}^{d,\mathrm{cls}} \right|.
\end{equation}
Since both discriminator heads operate on the same cascaded CSI tensor and the reduced feature representation must preserve the performance of both authentication and L-RIS identification, the global importance scores are fused as
\begin{equation} \label{eq:fusion} 
    \bar{\psi}_i = \max\left( \bar{\psi}_i^{\mathrm{bin}}, \bar{\psi}_i^{\mathrm{cls}} \right),
\end{equation} 
where the maximum operator ensures that any feature deemed important by either task is retained. Sorting the fused importance vector
$\bar{\psi}(\boldsymbol{\xi})=[\bar{\psi}_1,\ldots,\bar{\psi}_{M_{\mathrm{f}}}]$
in descending order produces a unified feature ranking, whose leading entries correspond to the CSI components that contribute most significantly to both M-RIS authentication and L-RIS identification.

In the second stage, we devise a feature selection strategy based on the relative significance of the fused SHAP values, retaining all input features whose importance scores lie above a threshold $\delta$, such that the sum of the SHAP values for the selected features accounts for a fraction $\delta$ of the aggregated SHAP values. The selection criterion for feature $\xi_i$ is expressed as follows
\begin{equation} \label{eq:selection_shap} 
    \mathcal{Z}_{\mathrm{SHAP}}(\delta) = \left\{ i \;\middle|\; \sum_{i \in \boldsymbol{\xi}_S} \bar{\psi}_i \geq \delta \cdot \sum_{j \in \boldsymbol{\xi}} \bar{\psi}_j \right\},
\end{equation}
where $\mathcal{Z}_{\mathrm{SHAP}}(\delta)$ is the retained index set, $\boldsymbol{\xi}_S = \{\xi_i \mid i \in \mathcal{Z}_{\mathrm{SHAP}}(\delta)\}$ is the reduced feature set of cardinality $\widetilde{M}_{\mathrm{f}} = |\boldsymbol{\xi}_S|$, and $\delta$ governs the trade-off between explanatory coverage and compression. Since the fused SHAP values are concentrated among the top-ranked features, moderately high values of $\delta$ (e.g., $\delta > 0.6$) ensure that the most influential features are retained across both tasks. Hence, $\delta$ is set according to the authentication performance required at deployment. The DeepSHAP-based feature selection process is summarized in Algorithm~\ref{alg:shap}.      {A compressed discriminator is subsequently retrained on an input in which only the $\widetilde{M}_{\mathrm{f}}$ entries of $\boldsymbol{\xi}_S$ are non-zero, and the widths of its layers are reduced to lower the parameter count, the authentication latency, and the computational complexity at inference for both heads.}

\begin{table}[t] \footnotesize
\centering

\caption{Simulation parameters and training configuration.}
\label{tab:sim_config}
\renewcommand{\arraystretch}{1.2}
\setlength{\tabcolsep}{6pt}
\scriptsize
\begin{tabular}{l l}
\toprule
\rowcolor{lightblue}
\textbf{Parameter} & \textbf{Setting} \\
\midrule
\rowcolor{lightblue!20}
\multicolumn{2}{c}{\textbf{DeepMIMO Dataset Configuration}} \\
\midrule
BS location & BS8 \\
L-RIS locations & \{BS6, BS7, BS10, BS15, BS17\} \\
M-RIS locations & \{BS4, BS5, BS9, BS16, BS18\} \\
$N_B$, $N_R$ & 64 \\
Number of multipaths & 7 \\
Active UEs & Row 1400--1422 and 2580--2602 \\
Carrier frequency & 60\,GHz \\
Pilot length $\tau$ & 8 \\
\midrule
\rowcolor{lightblue!20}
\multicolumn{2}{c}{\textbf{Phase 1: Adversarial GAN Training}} \\
\midrule
\multicolumn{2}{l}{\textit{Phase 1a: Adversarial GAN training}} \\
Epochs ($E_{1a}$) & 500 \\
Batch size ($B$) & 64 \\
Noise dimension ($d_z$) & 256 \\
Optimizer ($\mathcal{G}_{\psi}$ \& $\mathcal{D}_{\phi}$) & Adam ($\beta_1{=}0.5$, $\beta_2{=}0.999$, $\lambda_{\text{wd}}^{(1a)}{=}10^{-5}$) \\
Learning rate ($\alpha_\mathcal{G}^{(1a)}$, $\alpha_\mathcal{D}^{(1a)}$) & $10^{-4}$,\ $4\times10^{-4}$ \\
Loss weights & $\lambda_{\text{cls}}{=}1.0$,\ $\lambda_{\text{recon}}{=}5.0$,\ $\lambda_{\text{MSE}}{=}2.0$ \\
\addlinespace[2pt]
\multicolumn{2}{l}{\textit{Phase 1b: Distribution alignment fine-tuning}} \\
Epochs ($E_{1b}$) & 100 \\
Learning rate ($\alpha_\mathcal{G}^{(1b)}$, $\alpha_\mathcal{D}^{(1b)}$) & $5\times10^{-5}$,\ $5\times10^{-6}$ \\
Generator updates per D step ($n_G$) & 3 \\
R1 gradient penalty ($\lambda_{R1}$) & 15 \\
\midrule
\rowcolor{lightblue!20}
\multicolumn{2}{c}{\textbf{Phase 2: Binary-Head Fine-Tuning}} \\
\midrule
Epochs ($E_{2}$) & 200 \\
Augmentation noise ($\sigma_{\text{aug}}$) & 0.02 \\
Optimizer (binary head) & Adam ($\beta_1{=}0.5$, $\beta_2{=}0.999$, $\lambda_{\text{wd}}^{(2)}{=}10^{-4}$) \\
Learning rate ($\alpha^{{(2)}}$) & $2\times10^{-4}$ \\
\midrule
\rowcolor{lightblue!20}
\multicolumn{2}{c}{\textbf{Authentication and Feature Selection}} \\
\midrule
GDIA weight ($\gamma$) & 10 \\
SHAP selection threshold ($\delta$) & $\approx$0.63 ($\widetilde{M}_f{=}4{,}000$), $\approx$0.11 ($\widetilde{M}_f{=}500$) \\
\bottomrule
\end{tabular}
\end{table}
\begin{figure*}[t]
    \centering
    \captionsetup[subfigure]{skip=0.5pt}
    \begin{subfigure}[t]{0.33\linewidth}
        \centering
        \includegraphics[width=\linewidth]{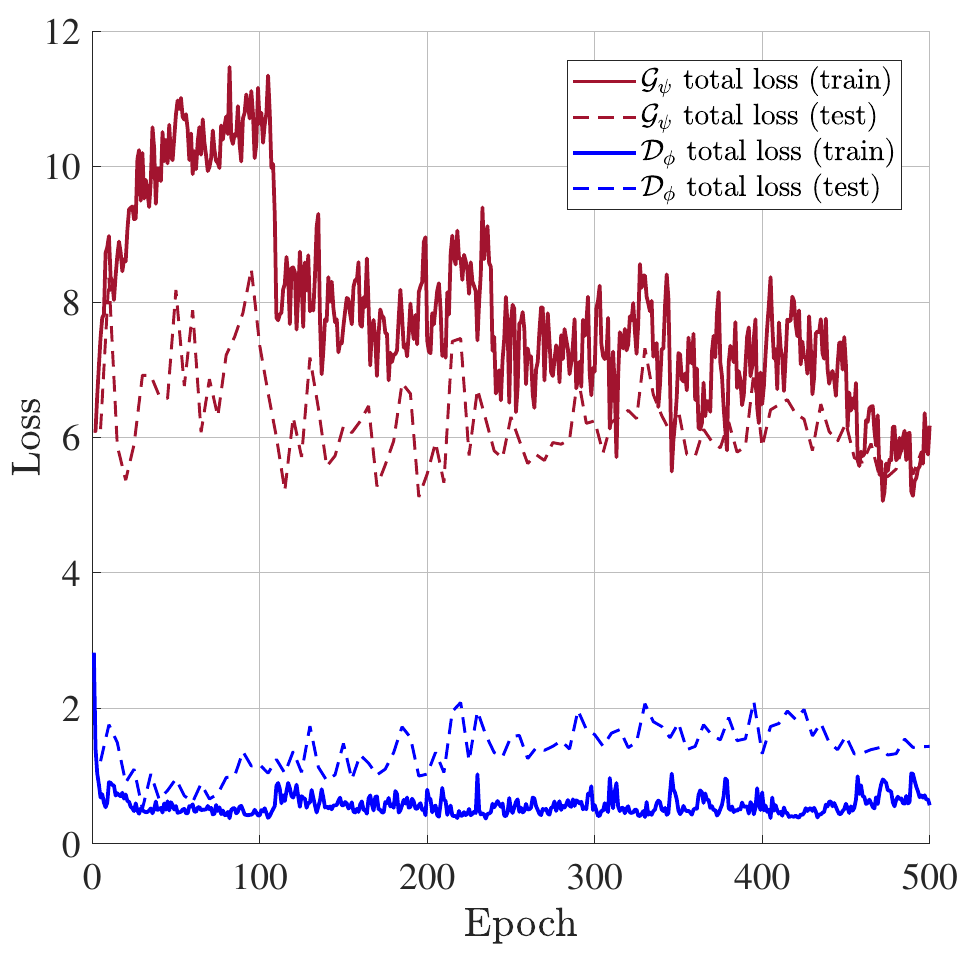}
        \caption{$\mathcal{D}_{\phi^{}}$ and $\mathcal{G}_{\psi^{}}$ total loss convergence.}
        \label{fig:total_loss}
    \end{subfigure}\hfill
    \begin{subfigure}[t]{0.33\linewidth}
        \centering
        \includegraphics[width=\linewidth]{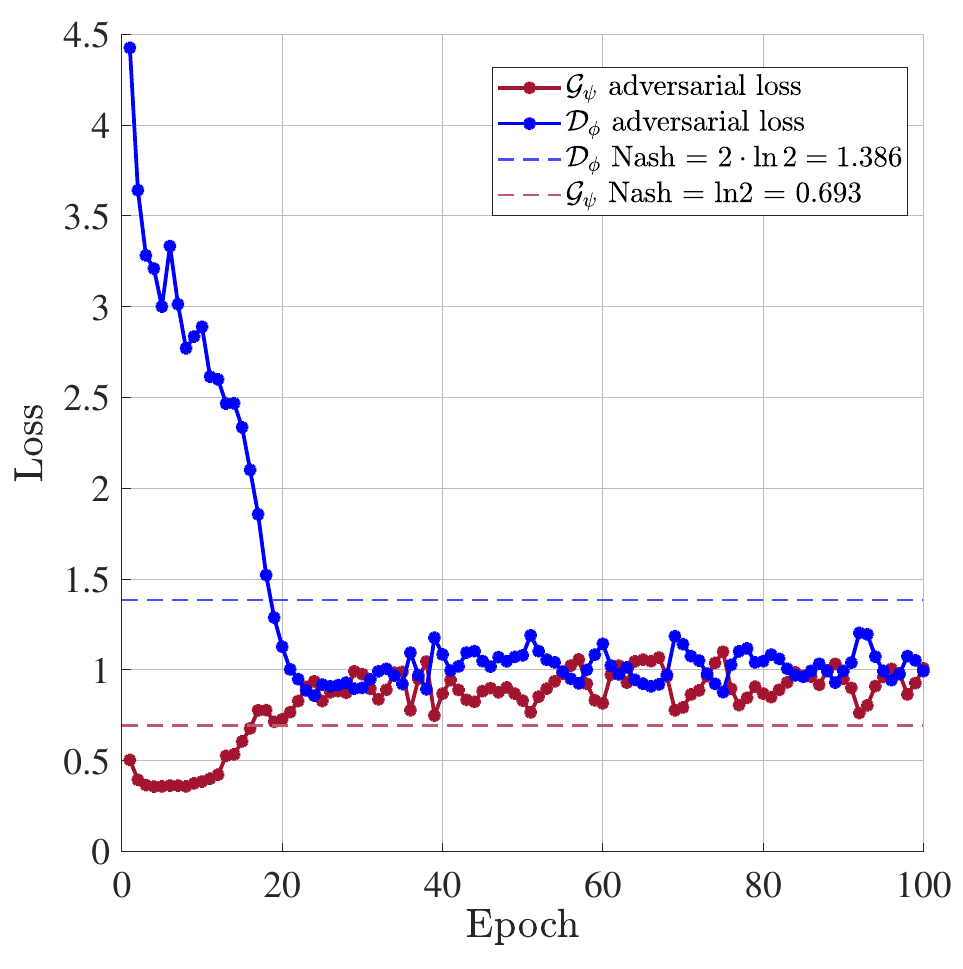}
        \caption{$\mathcal{L}^{\mathrm{adv}}_{\mathcal{D}_{\phi^{}}}$ and $\mathcal{L}^{\mathrm{adv}}_{\mathcal{G}_{\psi^{}}}$ loss convergence.}
        \label{fig:adv_loss}
    \end{subfigure}\hfill
    \begin{subfigure}[t]{0.31\linewidth}
        \centering
        \includegraphics[width=1.1\linewidth]{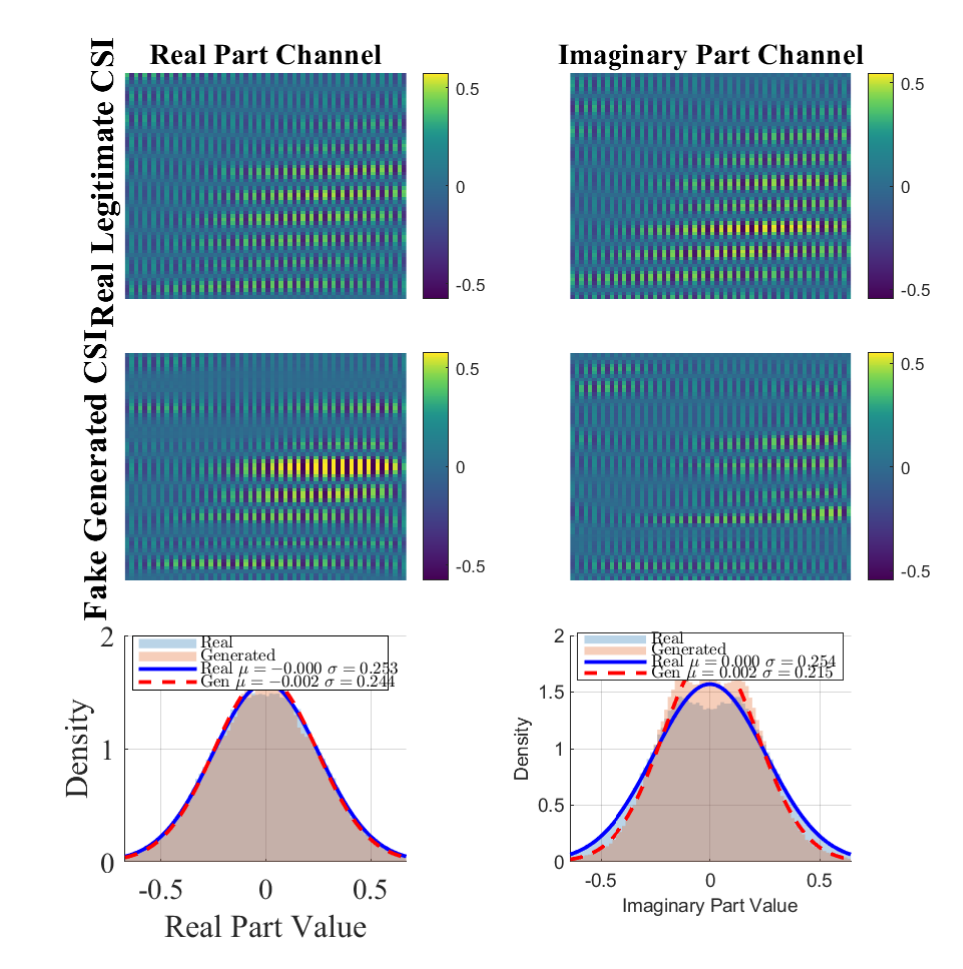}
    \caption{Real vs. generated CSI.}
        \label{fig:generator_output}
    \end{subfigure}
    \caption{Training convergence analysis.}
    \label{fig:training_analysis}
\end{figure*}

\section{Simulation Results And Analysis} \label{Sec:simulation}

\subsection{Dataset Generation and Training Configuration} \label{dataset_gen}

To validate our proposed conditional ACGAN-based M-RIS detection framework, we utilize realistic ray-tracing channels from the DeepMIMO dataset~\cite{alkhateeb2019deepmimo} with the outdoor \texttt{O1\_60} scenario as depicted in Fig.~\ref{fig:simsetup}. The channel matrices $\mathbf{G}^k$, $\mathbf{h}_u^k$, and $\mathbf{H}_u^k$ {$\in \mathbb{C}^{64\times 64}$} are generated using~\eqref{eq:G_channel}, \eqref{eq:h_channel} and~\eqref{eq:H_cascaded} with parameters detailed in Table~\ref{tab:sim_config}. {Each RIS contributes $501$ CSI samples, giving $2{,}505$ legitimate samples over the $5$ L-RIS classes and $501$ samples per M-RIS.} The collected dataset is preprocessed through several steps, including assigning labels to each CSI sample, converting the data into a normalized matrix format, and splitting it into training and testing sets. Specifically, normalization is performed by dividing each element of the cascaded channel matrix by the maximum absolute value observed.

The legitimate dataset is randomly partitioned per class into a $70\%$ training subset $\mathcal{D}_{\text{train}}$ and a $30\%$ testing subset $\mathcal{D}_{\text{test}}$.
{ Since each legitimate sample corresponds to a distinct UE position, the test samples come from UE positions that are not used for training and are interleaved with the training positions within the same UE regions. The M-RIS samples are never used for training, and all five M-RISs are located at RIS sites that do not appear in the training data.} {
The five M-RISs cover the two knowledge tiers of Section~\ref{Sec:attack_model}. M-RIS$^{m_1}$--M-RIS$^{m_3}$ are Tier~0 attackers, whose cascaded channels are ray-traced at their own locations. M-RIS$^{m_4}$ and M-RIS$^{m_5}$ are Tier~1 attackers that target L-RIS$^{\ell_4}$ and L-RIS$^{\ell_5}$, respectively. Their channels are generated with~\eqref{eq:tier1} using $\rho_{m_4}=0.73$ and $\rho_{m_5}=0.72$. This Tier~1 model is an attacker-favorable abstraction, since part of the attacker's channel is taken directly from that of its target, and M-RIS$^{m_4}$ and M-RIS$^{m_5}$ are therefore the most difficult attackers to detect.
}

Utilizing the processed $\mathcal{D}_{\text{train}}$ subset, the proposed conditional ACGAN is trained on the $5$ L-RIS classes following the two-phase schedule of Table~\ref{tab:sim_config}. Furthermore, the proposed architecture is developed using PyTorch~\cite{paszke2019pytorch} on a machine running an NVIDIA™ GeForce RTX 4060 GPU.
\subsection{Evaluation Metrics} \label{subsec:metrics}


\begin{figure*}[t]
    \centering
    \captionsetup[subfigure]{skip=1pt, font=footnotesize}
    \begin{subfigure}[b]{0.33\textwidth}
        \centering
        \includegraphics[width=\linewidth]{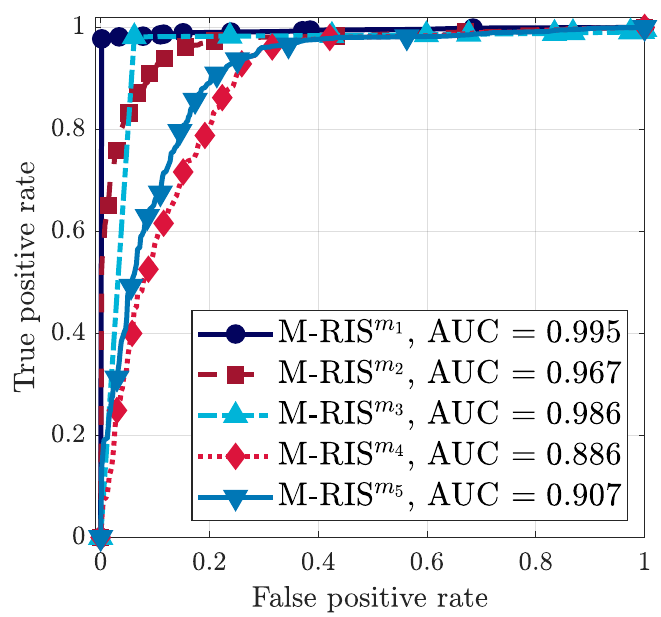}
        \caption{ROC curve under Strategy I.}
        \label{fig:roc}
    \end{subfigure}\hfill%
    \begin{subfigure}[b]{0.33\textwidth}
        \centering
        \includegraphics[width=\linewidth]{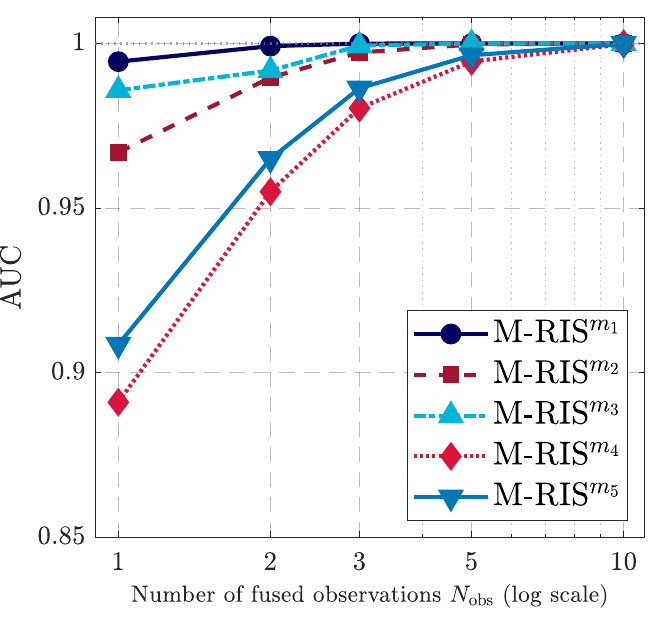}
        \caption{AUC vs. $N_{\mathrm{obs}}$.}
        \label{fig:auc_vs_K}
    \end{subfigure}\hfill%
    \begin{subfigure}[b]{0.33\textwidth}
        \centering
        \includegraphics[width=\linewidth]{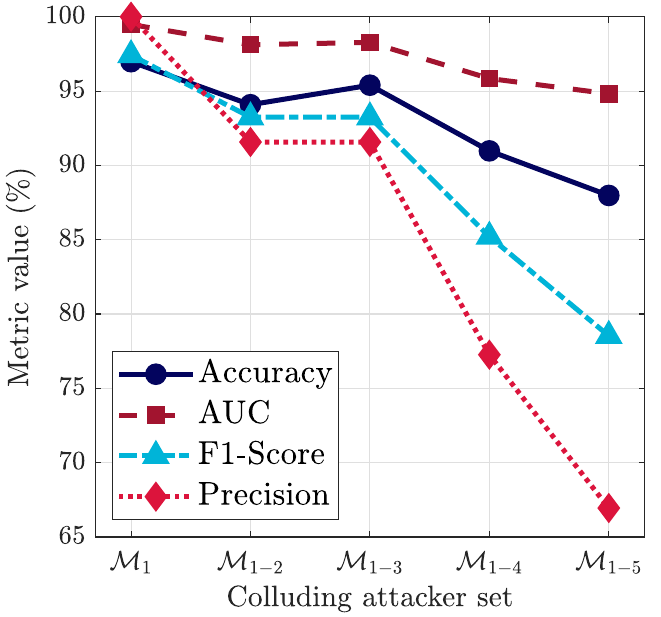}
        \caption{Strategy II analysis.}
        \label{fig:simultaneous_detection}
    \end{subfigure}\hfill%

    \caption{Discriminator performance evaluation.}
    \label{fig:Authentication_performance}
\end{figure*}

\begin{figure}[t]
    \centering
    \includegraphics[width=0.95\linewidth]{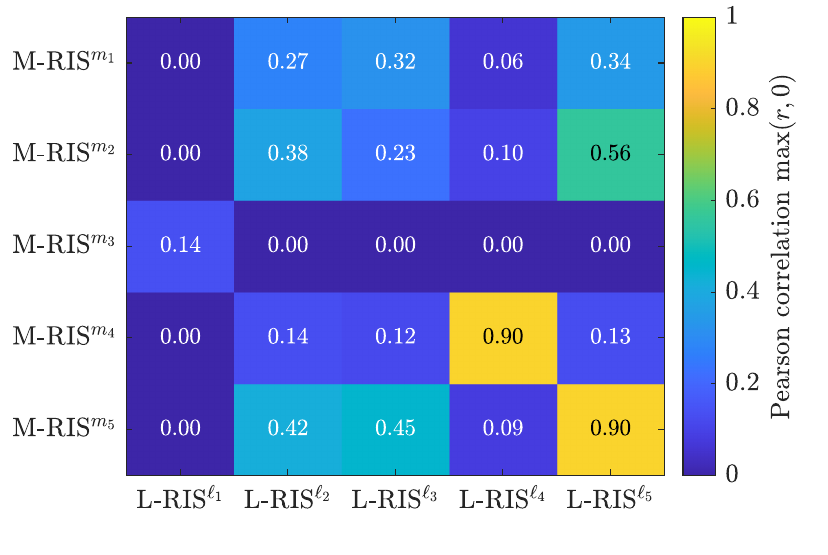}
    \caption{{Pearson correlation of M-RIS$^{m}$ and L-RIS$^{\ell}$ CSI.}}
    \label{fig:corr_ML}
\end{figure}

The authentication performance of the proposed framework is evaluated using standard classification metrics as follows
\begin{equation} 
\text{Accuracy} = \frac{CD + CR}{CD + CR + FA + MD},
\end{equation}
\begin{equation} 
P_d = \frac{CD}{CD + MD},
\end{equation}
\begin{equation} 
\text{Precision} = \frac{CD}{CD + FA},
\end{equation}
\begin{equation} 
\text{F1-Score} = \frac{2CD}{2CD + FA + MD},
\end{equation}
\begin{equation}
\text{AUC} = \int_{0}^{1} P_d(P_{fa}) \, d(P_{fa}),
\end{equation}
where AUC is the area under the receiver operating characteristic curve and $CD$, $CR$, $FA$, and $MD$ denote the number of correct detections, correct rejections, false alarms, and missed detections, respectively. Furthermore, the thresholds $\eta_{\mathrm{bin}}$ and $\eta_{\mathrm{A}}$ are set to reject $5\%$ of the legitimate samples and can therefore be recalibrated without retraining.

\subsection{Performance Evaluation}
\subsubsection{Convergence Analysis}
Fig.~\ref{fig:total_loss} illustrates the total training and test losses of $\mathcal{G}_{\psi^{}}$ and $\mathcal{D}_{\phi^{}}$ over 500 epochs. The discriminator loss remains consistently low throughout training, whereas the generator loss exhibits an initial peak during the first 100 epochs, which reflects the faster convergence of $\mathcal{D}_{\phi^{}}$. As training progresses, the generator loss gradually decreases and stabilizes, indicating convergence to an adversarial equilibrium between the two networks. Moreover, the train and test curves for both networks remain in close agreement throughout training, indicating that $\mathcal{G}_{\psi^{}}$ does not overfit to the legitimate channel distribution.
\begin{figure*}[t]
    \centering
    \newcommand{\figheight}{4.2cm}
    \begin{minipage}[t]{0.34\textwidth}
        \centering
        \vspace{0pt}
        \includegraphics[height=\figheight]
        {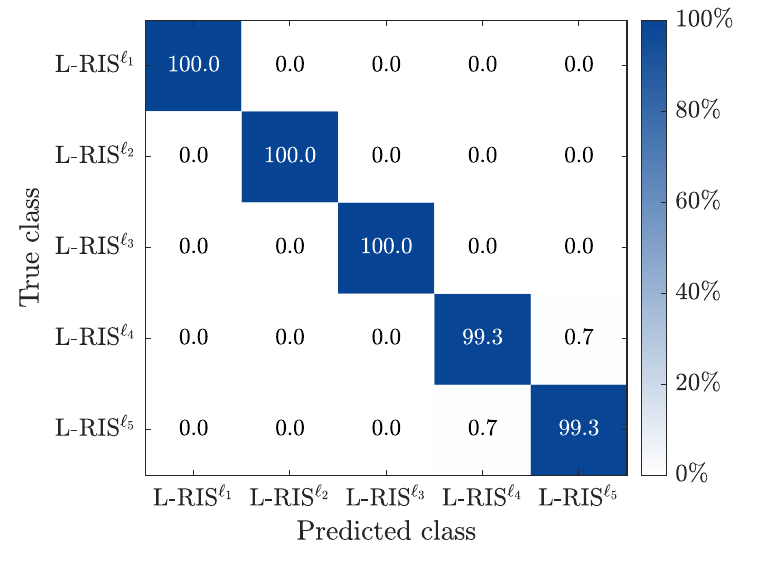}
        \caption{Multi-class L-RIS$^{\ell}$ identification.}
        \label{fig:CM_legitimate}
    \end{minipage}
    \hfill
    \begin{minipage}[t]{0.65\textwidth}
    \centering
    \vspace{0pt}

    \begin{subfigure}[t]{0.49\linewidth}
        \centering
        \vspace{0pt}
        \includegraphics[height=\figheight]
        {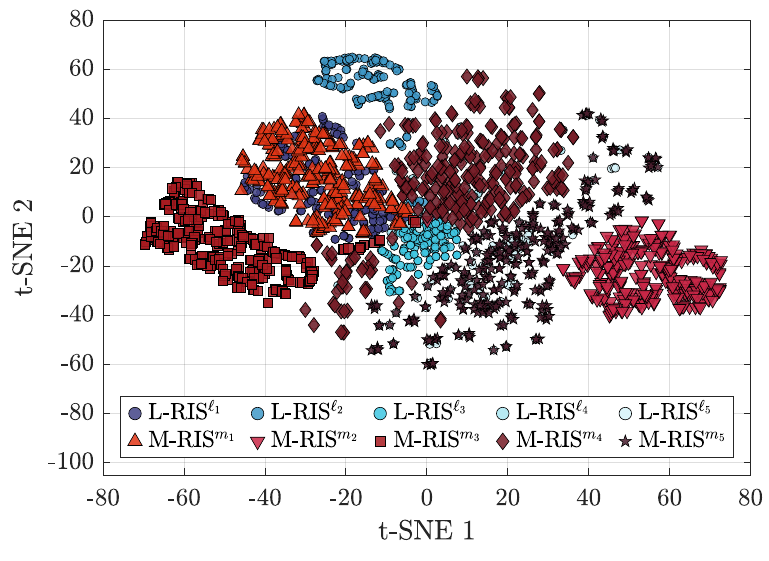}
        \caption{Feature space before $\mathcal{D}_{\phi^{}}$  training.}
        \label{fig:tsne_before}
    \end{subfigure}
    \hfill
    \begin{subfigure}[t]{0.49\linewidth}
        \centering
        \vspace{0pt}
        \includegraphics[height=\figheight]
        {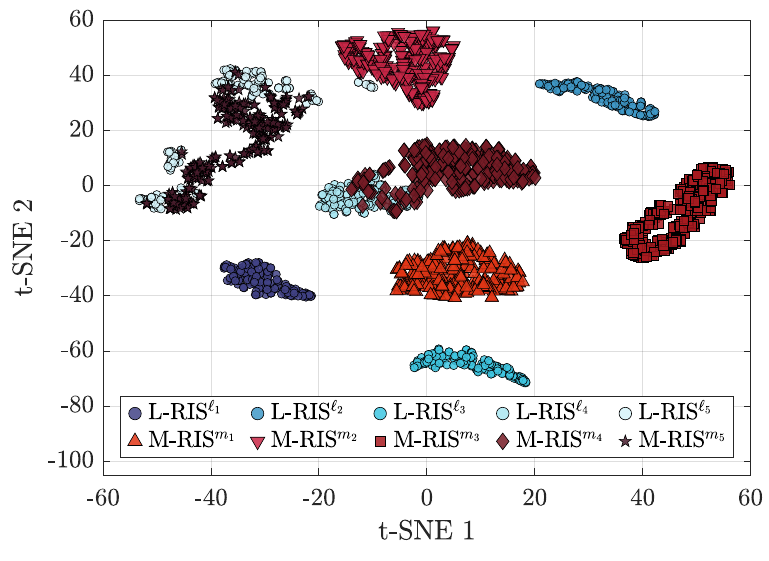}
        \caption{Feature space after $\mathcal{D}_{\phi^{}}$ training.}
        \label{fig:tsne_after}
    \end{subfigure}

    \caption{t-SNE analysis of the discriminator feature space.}
    \label{fig:tsne}
\end{minipage}
\end{figure*}
To examine the minimax dynamics underlying phase~1a, Fig.~\ref{fig:adv_loss} isolates the adversarial components 
$\mathcal{L}^{\mathrm{adv}}_{\mathcal{D}_{\phi^{}}}$ and $\mathcal{L}^{\mathrm{adv}}_{\mathcal{G}_{\psi^{}}}$, which settle near their 
theoretical reference values, with $\mathcal{L}^{\mathrm{adv}}_{\mathcal{D}_{\phi^{}}}  \approx 1.39$ and $\mathcal{L}^{\mathrm{adv}}_{\mathcal{G}_{\psi^{}}} \approx 0.69$. 
This convergence toward the Nash values implies $p_{\mathcal{G}} ({\tilde{\mathbf{H}}}_{\mathrm{gen}}^{m})$ $=$ $p_{\mathrm{r}}(\tilde{\mathbf{H}}^{\ell})$, that is, the generated channel distribution should become statistically indistinguishable from the real one, which is further illustrated in Fig.~\ref{fig:generator_output}. Specifically, the generated cascaded CSI preserves the spatial structure and magnitude patterns of the real legitimate channel rather than producing unstructured noise, while the distribution histograms show close overlap between the real and generated distributions for both the real and imaginary components. The proposed adversarial training thus reaches a stable, well-balanced equilibrium consistent with its theoretical formulation.
\subsubsection{Detection Performance Against M-RIS Attack} \label{sec:section V-C.2}
We evaluate the proposed framework under two distinct attack scenarios, as illustrated in Fig.~\ref{fig:Authentication_performance}. Strategy~I (single impersonation) is analyzed in Fig.~\ref{fig:roc}, which presents the per-attacker receiver operating characteristic (ROC) curves. The average AUC reaches $0.948$ across all attacks without any prior knowledge of attacker behavior during training. Moreover, detection performance varies across attacker identities, reflecting the degree of spatial channel similarity between each M-RIS$^{m}$ and the learned L-RIS distribution. Specifically, the Tier~0 attackers M-RIS$^{m_1}$ and M-RIS$^{m_3}$ achieve near-perfect separability (AUC $=$ $0.995$ and $0.986$, respectively), since their cascaded channels are only weakly correlated with any legitimate RIS ($r \le 0.34$), whereas M-RIS$^{m_2}$, whose channel is moderately correlated with L-RIS$^{\ell_5}$ ($r = 0.56$), reaches an AUC of $0.967$, as illustrated in Fig.~\ref{fig:corr_ML}. In contrast, the hardest cases arise when the attacker's cascaded channel closely resembles the legitimate distribution, as for the Tier~1 attackers M-RIS$^{m_4}$ and M-RIS$^{m_5}$, whose channels are strongly correlated with those of their targets L-RIS$^{\ell_4}$ and L-RIS$^{\ell_5}$ ($r = 0.90$, Fig.~\ref{fig:corr_ML}), degrading their AUC to $0.886$ and $0.907$, respectively. 
Furthermore, since the GDIA score $s_A$ in \eqref{eq:gdia} is computed independently for each observation, the BS is not restricted to make the authentication decision from a single CSI realization. Instead, it can average $s_A$ over $N_{\mathrm{obs}}$ independent observations of the same RIS$^k$, obtained from multiple simultaneously served UEs, without incurring additional latency. This averaging reduces the score variance while preserving the separation between legitimate and malicious RISs. For the most challenging attack scenario, M-RIS$^{m_4}$, the AUC improves from $0.886$ at $N_{\mathrm{obs}}=1$ to $1.000$ at $N_{\mathrm{obs}}=10$. Similar performance improvements are observed for the remaining attack sources as shown in Fig. \ref{fig:auc_vs_K}.

{Next, the discriminator is assessed under a more challenging scenario, Strategy~II (colluding attack), in which the discriminator is tested against a subset $\mathcal{M}_c$ of coordinated M-RISs that jointly impersonate several L-RIS identities, which is analyzed in Fig.~\ref{fig:simultaneous_detection}. With a single active colluding attacker ($\mathcal{M}_1$), the framework achieves $97.0\%$ accuracy and an AUC of $0.995$. However, performance degrades as attackers accumulate, falling to $88.0\%$ accuracy and $78.5\%$ F1 with all five active attackers.

This degradation indicates that the colluding attack becomes increasingly difficult to counter as the number of active M-RISs increases. Since each observation originates from a single M-RIS and is authenticated independently, every additional colluder gives the adversary another opportunity to be accepted. The likelihood of successful impersonation depends on the similarity between the cascaded CSI of each M-RIS and the enrolled fingerprint of the L-RIS it impersonates. In particular, M-RIS$^{m_4}$ and M-RIS$^{m_5}$ exhibit high CSI similarity to their respective target L-RISs, which results in an overlap between their malicious authentication scores and those of legitimate observations. Since $\mathcal{D}_{\phi^{\star}}$ is trained without actual M-RIS data, its learned decision boundary cannot fully exclude these previously unseen attack distributions, which accounts for the observed performance degradation.

}

\subsubsection{Multi-Class L-RIS Classification}

Beyond binary M-RIS detection, we evaluate the ability of the discriminator's auxiliary classifier head $\mathcal{D}^{\mathrm{cls}}_{\phi}$ 
to identify the specific L-RIS entity among the available configurations \{L-RIS$^{\ell_1}$, $\dots$, L-RIS$^{\ell_5}$\}. This classification is performed jointly with binary authentication, without incurring any additional signaling overhead. The resulting confusion matrix is presented in Fig.~\ref{fig:CM_legitimate}, where each row corresponds to the true RIS identity and each column to the 
predicted label; the diagonal entries therefore represent correct identifications. As depicted in Fig.~\ref{fig:CM_legitimate}, the auxiliary classifier achieves an overall multi-class accuracy of $99.74\%$. This high accuracy stems from the discriminator's learned feature representations, which capture spatially distinct cascaded channel signatures that are inherently discriminable across RIS locations, which confirms that joint optimization of the binary and classification heads is feasible, with the auxiliary classification loss $\mathcal{L}^{\mathrm{cls}}_{\mathcal{D}}$ in~\eqref{eq:d_cls} effectively regularizing the shared feature backbone without degrading the binary authentication head.
To further validate the discriminator's learned representations, Fig.~\ref{fig:tsne} presents a two-dimensional t-SNE projection of the $\mathcal{D}_{\phi^{\star}}$ shared-backbone features for all RIS identities before and after training. Prior to training, L-RIS$^{\ell}$ and M-RIS$^m$ samples are fully intermixed with no distinguishable cluster structure, confirming that the raw cascaded CSI space does not inherently support identity separation as illustrated in Fig.~\ref{fig:tsne_before}. After training, the feature space undergoes a pronounced geometric reorganization where each L-RIS$^{\ell_k}$ identity consolidates into a tight, well-separated cluster, while malicious samples are collectively displaced from the legitimate feature space as illustrated in Fig.~\ref{fig:tsne_after}. This spatial reorganization provides a geometric explanation for the high binary detection accuracy that stems from the clear margin between the legitimate and malicious regions, while the multi-class identification accuracy reflects the within-class compactness and between-class separation of the individual $\mathrm{RIS}^{\ell_k}$ clusters. {Nevertheless, M-RIS$^{m_4}$ remains overlapped with L-RIS$^{\ell_4}$, and M-RIS$^{m_5}$ with L-RIS$^{\ell_5}$, even after training (Fig.~\ref{fig:tsne_after}), which is consistent with their lower AUCs in Fig.~\ref{fig:roc}.}

\subsubsection{ Benchmark Comparison}
\begin{figure}[t]
    \centering
    \captionsetup[subfigure]{skip=1pt, font=footnotesize}
    \begin{subfigure}[b]{0.9\linewidth}
        \centering
        \includegraphics[width=\linewidth]{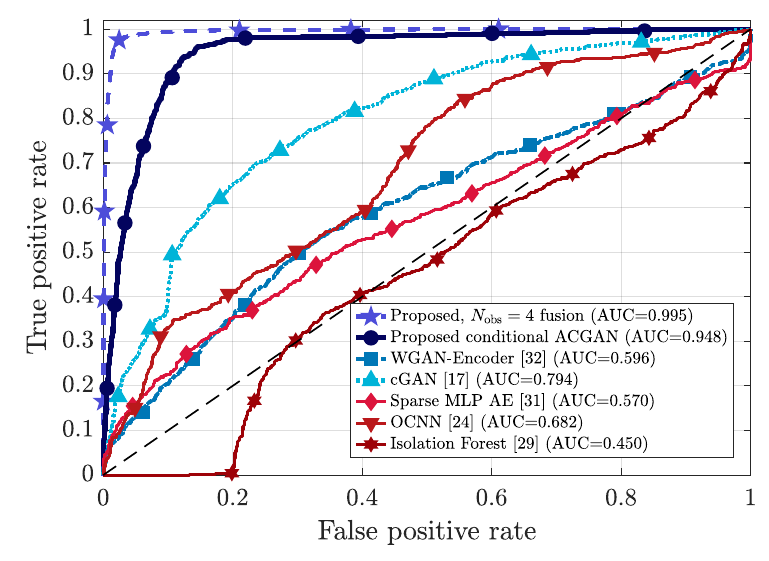}
        \caption{ROC benchmark comparison.}
        \label{fig:roc_benchmark}
    \end{subfigure}
    
    \vspace{1em}
    
    \begin{subfigure}[b]{0.9\linewidth}
        \centering
        \includegraphics[width=\linewidth]{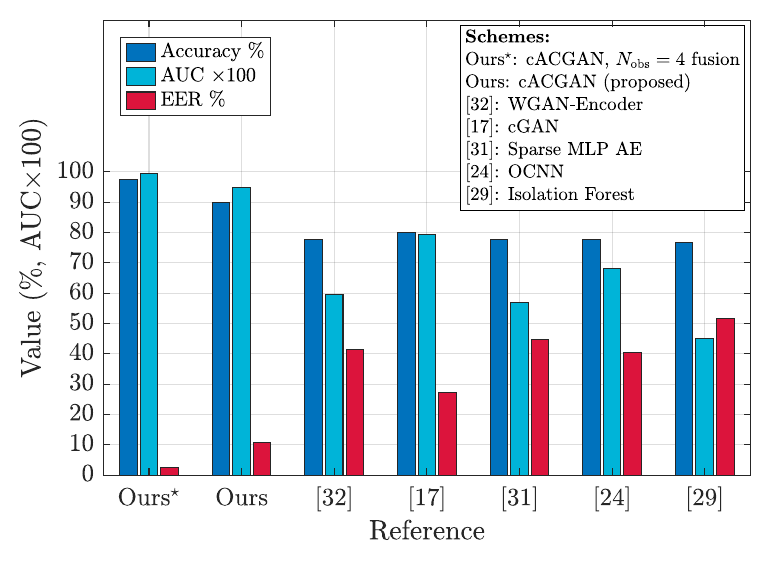}
        \caption{Benchmark metrics comparison.}
        \label{fig:auth_metrics}
    \end{subfigure}
    
   \caption{Performance comparison of the proposed scheme against baseline models.}
    \label{fig:benchmark}
\end{figure}

Fig.~\ref{fig:benchmark} compares the authentication performance of the proposed conditional ACGAN scheme against five representative baselines: WGAN-Encoder~\cite{xie2024novel}, cGAN~\cite{amira_icc2026}, sparse MLP autoencoder~\cite{senigagliesi2023autoencoder}, OCNN~\cite{senigagliesi2020comparison}, and iForest~\cite{germain2020physical}. All schemes operate under a one-class assumption and they require no prior data from M-RISs during training, and are evaluated under the colluding M-RIS attack, where the input data consists of the cascaded CSI with the same location and number of L-RIS and M-RISs detailed in Section~\ref{dataset_gen}. {For a fair comparison, the threshold of every scheme is set to maximize its accuracy.}

As shown by the ROC curves in Fig.~\ref{fig:roc_benchmark}, the proposed conditional ACGAN achieves the highest AUC and the lowest EER among all the methods compared. {This advantage stems from the conditional adversarial training mechanism. Unlike one-class approaches such as OCNN or iForest, which learn only a static boundary around legitimate channel observations, the proposed ACGAN generator continuously synthesizes diverse channel variations.} This adversarial process forces the discriminator to develop fine-grained decision boundaries that remain robust even when a malicious RIS attempts to mimic a legitimate one through channel similarity. Furthermore, competing schemes significantly degrade under {the colluding attack (Strategy~II)}, as quantified in Fig.~\ref{fig:auth_metrics}, with AUCs no higher than $0.794$ and EERs ranging from $27.2\%$ to $51.6\%$. In contrast, the proposed scheme maintains $89.8\%$ detection accuracy, an AUC of $0.948$, and an EER of $10.8\%$, which multi-snapshot fusion with $N_{\mathrm{obs}}=4$ improves to $97.6\%$, $0.995$, and $2.5\%$, respectively.


\subsubsection{Robustness Analysis}
\begin{figure}[t]
    \centering
    \includegraphics[width=0.9\linewidth]{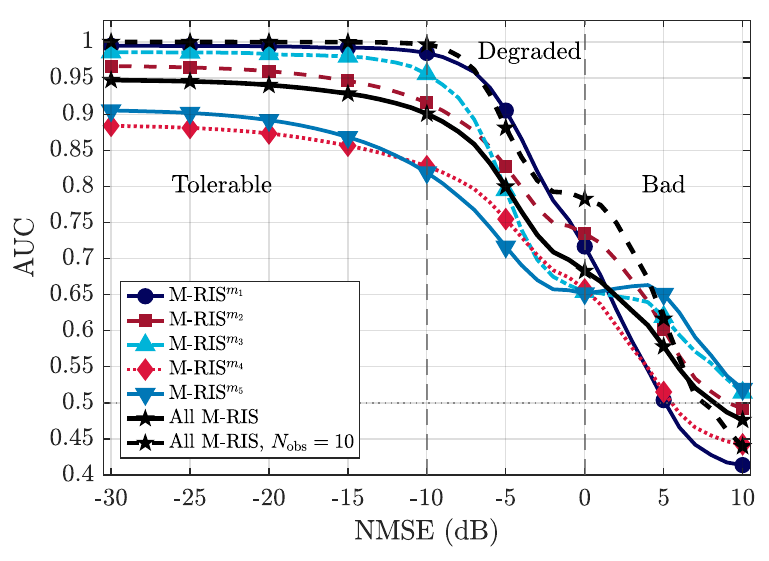}
    \caption{AUC vs NMSE.}
    \label{fig:csi_nmse}
\end{figure}

{
To evaluate the robustness to channel-estimation errors, the trained discriminators are tested, without retraining, on estimated cascaded channels $\hat{\mathbf{H}}_u^{k}=\mathbf{H}_u^{k}+\mathbf{E}$, where $\mathbf{E}$ has i.i.d.\ $\mathcal{CN}(0,\sigma_e^2)$ entries with the same variance for legitimate and malicious observations. The estimation quality is described by the normalized mean squared error (NMSE) as follows
  \begin{equation}
    \mathrm{NMSE} = \frac{\mathbb{E}\big[\|\hat{\mathbf{H}}_u^{k} - \mathbf{H}_u^{k}\|_F^2\big]}{\mathbb{E}\big[\|\mathbf{H}_u^{k}\|_F^2\big]},
  \end{equation}
which depends on the pilot SNR and on the estimator, and is swept from $-30$\,dB to $10$\,dB, as illustrated in Fig.~\ref{fig:csi_nmse}. For NMSE values up to $-10$\,dB, the L-RIS identification accuracy remains above $99.0\%$, and the AUC decreases from $0.948$ for error-free CSI to $0.928$ at $-15$\,dB and $0.901$ at $-10$\,dB, where the Tier~1 attackers M-RIS$^{m_4}$ and M-RIS$^{m_5}$ degrade the most (AUC $0.828$ and $0.819$). Multi-snapshot fusion with $N_{\mathrm{obs}}=10$ keeps the AUC at $1.000$ at $-15$\,dB and $0.996$ at $-10$\,dB, since independent estimation errors average out over observations. For NMSE values above $-10$\,dB, the error masks the cascaded-CSI fingerprints, and a more accurate channel estimate is required.}

Since $\mathcal{D}_{\phi^{\star}}$ is trained on error-free CSI, an estimation error makes every observation look less like the enrolled fingerprints and lowers the legitimacy score of legitimate and malicious observations alike. Because this shift affects all observations, recalibrating $\eta_{\mathrm{A}}$ from legitimate scores at the operating NMSE compensates for it without attacker data or retraining.

Besides the pilot SNR, UE mobility and hardware impairments also contribute to the estimation error. Both channel aging caused by UE movement between estimation and authentication and time-varying impairments, such as phase noise, low-resolution quantization and RIS phase-control errors, add a random distortion to every estimate and thus raise the effective NMSE, whose impact is quantified in Fig.~\ref{fig:csi_nmse}.

\begin{figure*}[!t]
    \centering
    \subfloat[SHAP attribution map.\label{fig:shap_analysis}]{%
        \includegraphics[width=0.22\textwidth]{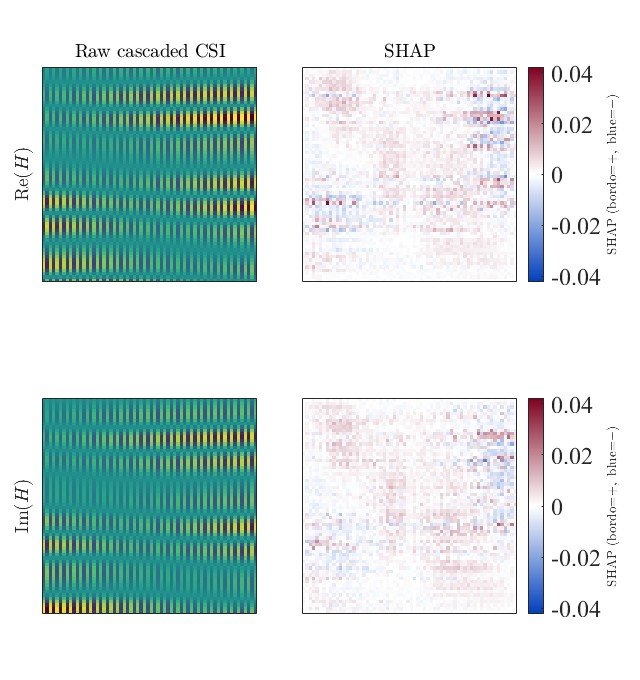}%
    }
    \hfil
    \subfloat[SHAP importance.\label{fig:cum_importance}]{%
        \includegraphics[width=0.24\textwidth]{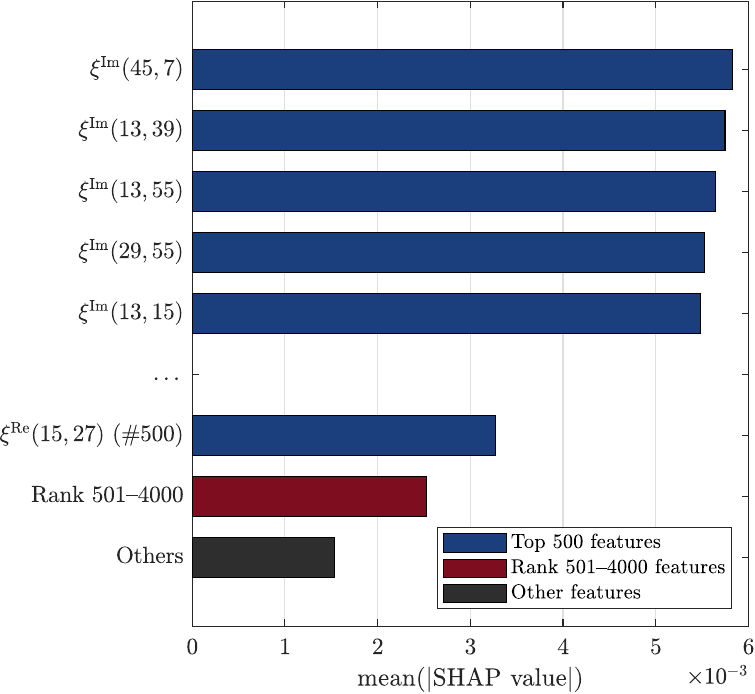}%
    }
    \hfil
    \subfloat[Model B AUC vs. $N_{\mathrm{obs}}$.\label{fig:auc_vs_K_modelB}]{%
        \includegraphics[width=0.26\textwidth]{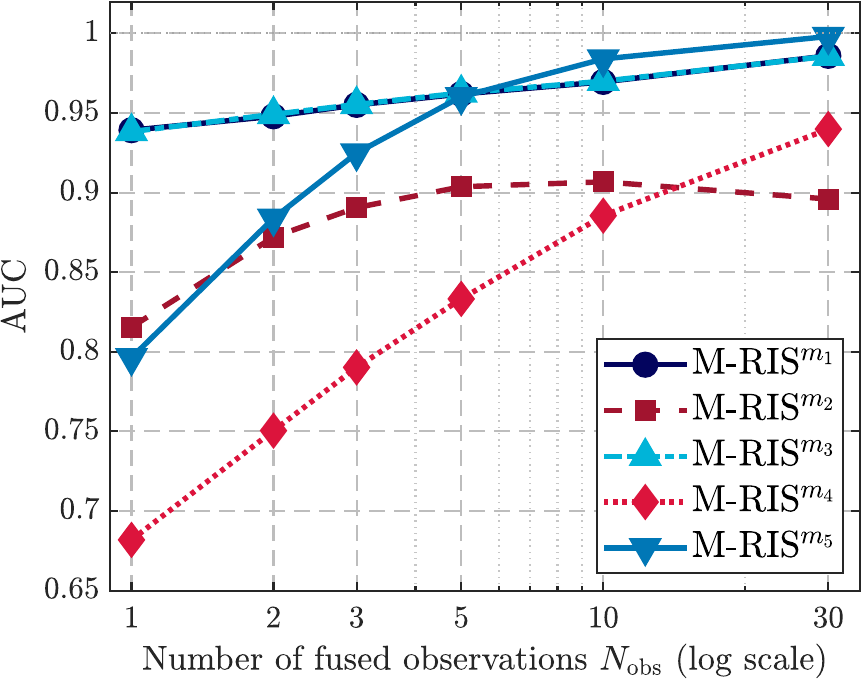}%
    }
    \hfil
    \subfloat[Model C AUC vs. $N_{\mathrm{obs}}$.\label{fig:auc_vs_K_modelC}]{%
        \includegraphics[width=0.26\textwidth]{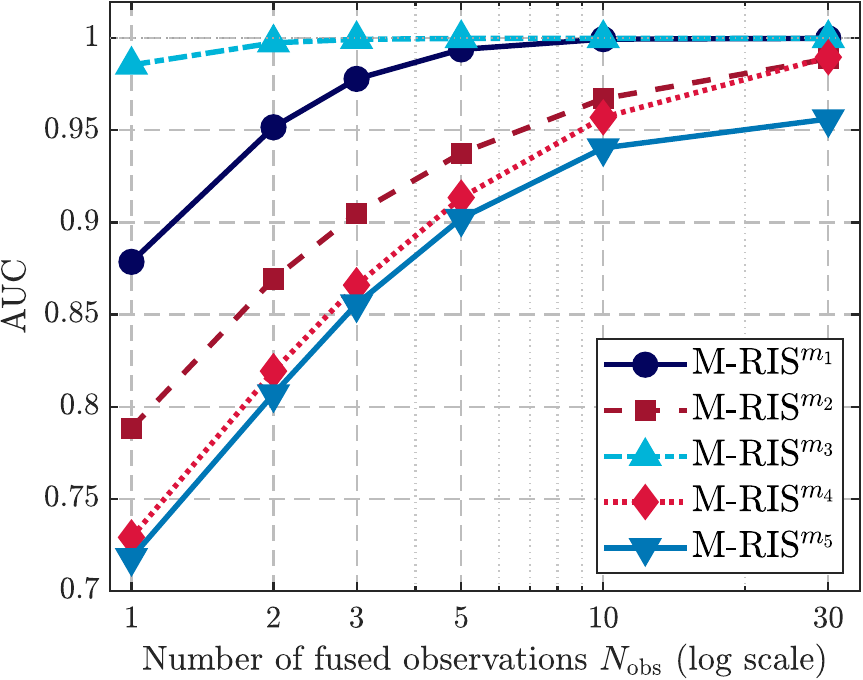}
    }
    \caption{DeepSHAP-guided discriminator compression analysis.}
    \label{fig:shap_analysis_combined}
\end{figure*}
\begin{table}[t]
\centering
\footnotesize
\renewcommand{\arraystretch}{1.15}
\caption{Statistics over $9$ training runs.}
\label{tab:seed_study}
\begin{tabular}{l c c}
\toprule
Metric & Reported (seed~2026) & $9$ runs \\
\midrule
AUC & 0.948 & $0.936 \pm 0.029$ \\
EER (\%) & 10.8 & $12.2 \pm 2.0$ \\
Accuracy (\%) & 88.0 & $79.2 \pm 16.4$ \\
F1-score (\%) & 78.5 & $70.6 \pm 11.7$ \\
Accuracy, $N_{\mathrm{obs}}=10$ (\%) & 99.2 & $99.0 \pm 0.4$ \\
L-RIS ID accuracy (\%) & 99.74 & $98.88 \pm 1.64$ \\
\bottomrule
\end{tabular}
\end{table}
\begin{table}[t]
\centering
\small
\caption{Performance under 3GPP CDL channels.}
\label{tab:3gpp}
\renewcommand{\arraystretch}{1.25}
\setlength{\tabcolsep}{1pt}
\begin{tabular*}{\columnwidth}{@{}l@{\extracolsep{\fill}}ccccccc@{}}
\hline
Test data, model & $m_1$ & $m_2$ & $m_3$ & $m_4$ & $m_5$ & AUC & ID (\%) \\
\hline
DeepMIMO, reported & 0.995 & 0.967 & 0.986 & 0.886 & 0.907 & 0.948 & 99.7 \\
3GPP, no retraining & 0.750 & 0.657 & 0.798 & 0.430 & 0.652 & 0.658 & 55.9 \\
3GPP, retrained    & 0.891 & 0.744 & 0.976 & 0.633 & 0.790 & 0.807 & 97.9 \\
3GPP, retrained$^{\dagger}$ & 0.903 & 0.897 & 0.997 & 0.870 & 0.780 & 0.889 & 99.5 \\
\hline
\multicolumn{8}{@{}l}{\footnotesize $^{\dagger}$\,$\alpha_\mathcal{G}^{(1a)}=\alpha_\mathcal{D}^{(1a)}=10^{-4}$ selected with legitimate data only.} \\
\end{tabular*}
\end{table}
\begin{table*}[t]
\centering

\setlength{\tabcolsep}{4pt}
\caption{Compressed discriminator performance summary.}
\label{tab:compression_summary}
\begin{tabular}{lcccccccccc}
\toprule
 & \multicolumn{3}{c}{Complexity} & Latency ($B$=32) & \multicolumn{6}{c}{AUC} \\
\cmidrule(lr){2-4}\cmidrule(lr){5-5}\cmidrule(lr){6-11}
Model & Params & GFLOPs & \%Orig. & CPU(ms) & colluding M-RIS$^{m}$ & M-RIS$^{m_1}$ & M-RIS$^{m_2}$ & M-RIS$^{m_3}$ & M-RIS$^{m_4}$ & M-RIS$^{m_5}$ \\
\midrule
A (original) & 11.67M & 0.223 & 100  & 1.932 & 0.936 & 0.945 & 0.959 & 0.980 & \cellcolor{red!25}\textbf{0.893} & 0.902 \\
B ($\widetilde{M}_f$=4,000) & 5.41M & 0.062 & 46.4 & 0.714 & 0.834 & 0.939 & 0.818 & 0.938 & \cellcolor{red!25}\textbf{0.679} & 0.797 \\
C ($\widetilde{M}_f$=500) & 1.15M & 0.016 & 9.8 & 0.120 & 0.820 & 0.880 & 0.790 & 0.985 & 0.726 & \cellcolor{red!25}\textbf{0.721} \\
\bottomrule
\end{tabular}
\end{table*}

\subsubsection{Statistical Reliability}
To assess the statistical reliability of the results, the complete offline training pipeline was repeated with $9$ independent random seeds, which control the network initialization, the noise samples, and the mini-batch order. Table~\ref{tab:seed_study} reports the reported model and the mean and standard deviation of the authentication metrics over these runs. The reported model lies within the spread of the runs ($z=+0.44$), and $7$ of the $9$ runs reach an AUC of at least $0.94$. The most difficult attacker is a Tier~1 M-RIS in $7$ of the $9$ runs, and multi-snapshot fusion with $N_{\mathrm{obs}}=10$ raises the accuracy to at least $98.2\%$ in every run.

\subsubsection{Evaluation Under 3GPP TR~38.901 CDL Channels}

{
To evaluate the framework beyond the ray-traced DeepMIMO channels, we generated a second dataset with the same deployment, in which the BS--RIS and RIS--UE channels of all RISs follow the clustered delay line (CDL) model of 3GPP TR~38.901~\cite{R2}. The CDL-D and CDL-B profiles are used for the LOS and NLOS links, respectively, with the UMi street-canyon delay and angular spreads {at a carrier frequency of $60$~GHz, over a $100$~MHz bandwidth. The M-RISs are generated as in Section~V-A and Table~VI summarizes the results. Without retraining, the discriminator trained on the DeepMIMO dataset {no longer recognizes the L-RISs reliably, since its L-RIS identification accuracy falls to} $55.9\%$ {and its AUC drops from} $0.948$ to $0.658$. Therefore, the offline training must use CSI collected in the deployment environment. Moreover, after retraining on the 3GPP dataset with the same training settings, the framework identifies the L-RISs with an accuracy of $97.9\%$ and reaches an AUC of $0.807$. Additionally, with $\alpha_\mathcal{G}^{(1a)}=\alpha_\mathcal{D}^{(1a)}=10^{-4}$, {the identification accuracy rises to $99.5\%$ and the AUC to $0.889$.} In both cases, the cascaded CSI of the L-RISs and M-RISs remains distinguishable under standardized channels, while the absolute detection performance depends on the propagation environment.}}

\subsubsection{DeepSHAP-Guided Discriminator Compression}
To understand the driving factors behind the discriminator's authentication decisions, we conduct a feature importance analysis using DeepSHAP. Fig.~\ref{fig:shap_analysis} illustrates the resulting signed attribution maps for a representative sample, alongside the ranked distribution of fused SHAP importance within the selected top-$\widetilde{M}_f$ feature subset (Fig.~\ref{fig:cum_importance}). The attribution maps reveal that the discriminator's decisions are driven by a spatially diffuse importance profile rather than a spatially concentrated region, with attribution magnitudes scattered broadly across both the real and imaginary components. 

To translate the DeepSHAP-based feature ranking into a {joint reduction in input dimensionality and model size}, we evaluate two compressed discriminator variants Model~B and Model~C against the original $\mathcal{D}_{\phi^{\star}}$ (Model~A), {whose performance is summarized in Table~\ref{tab:compression_summary} and} whose architectures, inputs, and outputs are detailed in Table~\ref{tab:compressed_arch}. 

\begin{table}[t]
\centering
\footnotesize
\setlength{\tabcolsep}{3pt}
\renewcommand{\arraystretch}{1.15}
\caption{ Proposed discriminator architectures.}
\label{tab:compressed_arch}
\begin{tabular}{lccc}
\toprule
 & {Model A} & {Model B} & {Model C} \\
\midrule
Input tensor & $2\times64\times64$ & $2\times64\times64$ & $2\times64\times64$ \\
Non-zero input entries & 8,192 (100\%) & 4,000 (48.8\%) & 500 (6.1\%) \\
Block 1 output & $64\times32\times32$ & $32\times32\times32$ & $16\times32\times32$ \\
Block 2 output & $128\times16\times16$ & $64\times16\times16$ & $32\times16\times16$ \\
Block 3 output & $256\times8\times8$ & $128\times8\times8$ & $64\times8\times8$ \\
Block 4 output & $512\times4\times4$ & $256\times4\times4$ & $128\times4\times4$ \\
Flatten & 8,192 & 4,096 & 2,048 \\
Shared FC & 1,024 & 1,024 & 448 \\
Head hidden layer & 256 & 256 & 64 \\
Outputs & \multicolumn{3}{c}{$s_{\mathrm{bin}}\in[0,1]$,\ $\mathbf{s}_{\mathrm{cls}}\in\Delta^{4}$} \\
\bottomrule
\end{tabular}
\end{table}
Models~B and~C operate on the same $2\times64\times64$ cascaded CSI tensor as Model~A, in which only the top-ranked $\widetilde{M}_f = 4{,}000$ ($48.8\%$ of $M_f = 8{,}192$) and $\widetilde{M}_f = 500$ ($6.1\%$) SHAP-selected entries are retained, respectively, while the remaining entries are set to zero. On the architectural side, Model~B halves the convolutional channel width of $\mathcal{D}_{\phi^{\star}}$ while keeping its fully connected head at full width, which yields 46.4\% of the original parameter count (5.41\,M). Additionally, Model~C further reduces the convolutional channel width to one quarter of $\mathcal{D}_{\phi^{\star}}$'s, narrows the fully connected bottleneck from $1024$ to $448$ channels, and reduces the hidden layer of each head from $256$ to $64$ units, which together reduce the parameter count to $9.8\%$ of the original ($1.15$\,M).

Table~\ref{tab:compression_summary} \footnote{The AUC values in Table~\ref{tab:compression_summary} are averaged over the same $9$ independent training runs as in Table~\ref{tab:seed_study}. In each run, Models~B and~C are trained on the DeepSHAP ranking of the Model~A of the same run.} summarizes the parameter count, computational complexity, inference latency, and authentication performance of the three model variants under both Strategy~I and Strategy~II attacks across the five M-RIS$^{m}$ sources. Model~B retains 46.4\% of the original parameters while {reducing the input dimensionality to 48.8\% of that} of Model~A. {Under the colluding attack, its AUC decreases from $0.936$ to $0.834$. For individual attacks, the AUC remains nearly unchanged for M-RIS$^{m_1}$, decreases by $4.3\%$, $11.6\%$, and $14.7\%$ for M-RIS$^{m_3}$, M-RIS$^{m_5}$, and M-RIS$^{m_2}$, respectively, and by $24.0\%$ for M-RIS$^{m_4}$, which is the worst case of Model~B (AUC $0.679$).} Model~C further compresses the architecture, reducing the parameter count to $9.8\%$ of the original model {and the input dimensionality to only $6.1\%$}. {Its colluding AUC of $0.820$ remains comparable to that of Model~B, and its worst case is M-RIS$^{m_5}$ (AUC $0.721$, a $20.1\%$ decrease), which is higher than the worst case of Model~B.} 
{Thus, Models~B and~C incur average AUC reductions of $11.0\%$ and $12.6\%$, respectively, indicating that the DeepSHAP-selected entries preserve most of the authentication-relevant cascaded CSI features on average, despite substantial compression. However, their worst-case reductions are $1.6$ to $2.2$ times as large. In all three models, the worst case is a Tier~1 M-RIS, which differs from its target L-RIS only in fine-grained CSI entries of low average importance. Hence, the worst-case AUC, and not only the average degradation, must be verified for each compressed model.}




To assess whether the AUC degradation can be mitigated, the multi-snapshot fusion is applied to the compressed $\mathcal{D}_{\phi^{\star}}$ variants. As illustrated in Fig.{~}\ref{fig:auc_vs_K_modelB}, under moderate compression, fusion substantially improves authentication performance. {At $N_{\mathrm{obs}}=10$, the AUC of Model~B increases from $0.679$ to $0.886$ for its most challenging attacker, M-RIS$^{m_4}$, and from $0.797$ to $0.984$ for M-RIS$^{m_5}$.} Similarly, under aggressive compression in Fig.\ref{fig:auc_vs_K_modelC}, multi-snapshot fusion continues to improve authentication performance.  {At $N_{\mathrm{obs}}=10$, the AUC of Model~C increases from $0.726$ to $0.959$ for M-RIS$^{m_4}$ and from $0.721$ to $0.939$ for its most challenging attacker, M-RIS$^{m_5}$.}

\subsubsection{Computational Complexity Analysis}
The complexity of the proposed framework is governed by the structure of the discriminator $\mathcal{D}_{\phi^{\star}}$ and the generator $\mathcal{G}_{\psi^{\star}}$, where the number of trainable parameters of either network scales as $\mathcal{O}(\kappa^2\sum_i C_{i-1}C_i + NF)$, where $\kappa$ is the kernel size, $C_i$ is the per-layer channel width, $N$ is the flattened backbone size, and $F$ is the fully connected width. Each training iteration combines one discriminator and $n_G$ generator forward/backward passes, so that the total training cost over the three training phases scales as $\mathcal{O}(\frac{N_{\text{train}}}{B}E(1+n_G)(|\phi|+|\psi|))$. {The two DeepSHAP explainers are executed only once, offline, after training, and do not affect the online authentication phase. Their cost scales as $\mathcal{O}\big(|\mathcal{S}_{\mathrm{B}}|\,(|\mathcal{S}_{\mathrm{T}}| + L\,|\mathcal{S}_{\mathrm{T}}^{\mathrm{leg}}|)\,C_{\mathrm{fb}}\big)$, where $C_{\mathrm{fb}}$ is the cost of one forward and backward pass through $\mathcal{D}_{\phi^{\star}}$. At deployment, only the retained feature indices $\mathcal{Z}_{\mathrm{SHAP}}(\delta)$ and the compressed discriminator are used, thus no SHAP computation is performed during online authentication.}

In contrast, online inference relies solely on $\mathcal{D}_{\phi^{\star}}$, since $\mathcal{G}_{\psi^{\star}}$ is discarded after training and the retained index set $\mathcal{Z}_{\mathrm{SHAP}}(\delta)$ is fixed offline, so that neither the generator nor the DeepSHAP explainers add any deployment-time cost. Thus, the inference complexity reduces to $\mathcal{O}(|\phi|)$ alone.

By halving the discriminator's convolutional channel width (Table~\ref{tab:compressed_arch}), Model~B cuts trainable parameters by $53.6\%$ and GFLOPs by $72.2\%$ relative to the original discriminator, which yields a $63.0\%$ reduction in CPU inference latency. Model~C, which additionally narrows the fully connected bottleneck and head layers, pushes these reductions further to $90.2\%$ fewer parameters, $92.8\%$ fewer GFLOPs, and a $93.8\%$ reduction in CPU latency relative to Model~A, at the cost of a noticeable drop in authentication performance.

{The proposed framework is particularly suitable for deployments with fixed BS and L-RIS installations, such as RISs mounted on building facades or deployed in industrial environments. In these scenarios, enrollment requires only a one-time collection of legitimate samples. Both model training and DeepSHAP-based feature analysis are performed offline, while online authentication involves only one cascaded CSI estimation and a single discriminator forward pass (Table~\ref{tab:compression_summary}). Model retraining is required only after infrastructure changes.}

\section{Conclusion} \label{Sec:conclusion}
In this paper, we proposed a lightweight physical layer authentication framework based on a conditional ACGAN to defend against M-RIS impersonation attacks. The proposed dual-head discriminator jointly performs binary authentication and L-RIS identification without additional signaling overhead, while the GDIA score provides reliable discrimination even when the attacker closely matches the legitimate channel statistics. Extensive simulation results demonstrated robust authentication performance under both single-attacker and colluding attack scenarios, consistently outperforming the considered baseline schemes. DeepSHAP analysis revealed a spatially distributed authentication fingerprint and enabled effective feature-based discriminator compression. The resulting compressed discriminator preserves high authentication performance while significantly reducing the input dimensionality and the computational complexity. Future work will investigate robustness against active and adaptive adversaries, resilience to practical hardware impairments, and experimental validation on an over-the-air testbed.
 \section*{Acknowledgment}
This work was supported in part by King Abdullah University of Science and Technology (KAUST) and by the Scientific and Technological Research Council of Turkey (TUBITAK) under grant 123E226.
\balance
\ifCLASSOPTIONcaptionsoff
  \newpage
\fi
\bibliographystyle{IEEEtran}
\bibliography{references}
\end{document}